\documentclass[aps,prd,twocolumn,superscriptaddress,nofootinbib,preprintnumbers]{revtex4-2}

\usepackage{graphicx}
\usepackage{hyperref}
\usepackage{amsmath}
\usepackage{amssymb}
\usepackage{subcaption}
\usepackage{multirow}
\usepackage{booktabs}
\usepackage{placeins}
\usepackage{orcidlink}
\usepackage{lettrine}
\usepackage{xcolor}
\usepackage{bm}

\newcommand{\fsidm}{f_{\rm SIDM}}

\begin{document}

\title{Dark Matter Polytonality: \\
Signatures of Fractional Self-Interacting Dark Matter on Halo Structure}

\author{Shahed~Shayan~Arani\,\orcidlink{0009-0005-4168-2858}}
\email{sshayanarani@ucsd.edu}
\affiliation{Department of Physics, University of California, San Diego, La Jolla, CA 92093-0319}
\affiliation{Center for Dark Cosmology and Gravitation, University of California, San Diego, La Jolla, CA 92093-0319}

\author{Sandip~Roy\,\orcidlink{0000-0002-7638-7454}}
\email{sandiproy@ucsd.edu}
\affiliation{Department of Astronomy \& Astrophysics, University of California, San Diego, La Jolla, CA 92093-0319}
\affiliation{Center for Dark Cosmology and Gravitation, University of California, San Diego, La Jolla, CA 92093-0319}

\author{Ethan O. Nadler\,\orcidlink{0000-0002-1182-3825}}
\email{enadler@ucsd.edu}
\affiliation{Department of Astronomy \& Astrophysics, University of California, San Diego, La Jolla, CA 92093-0319}
\affiliation{Center for Dark Cosmology and Gravitation, University of California, San Diego, La Jolla, CA 92093-0319}

\date{October 2026}

\begin{abstract}
Many dark matter (DM) theories allow for non-gravitational interactions between DM particles. Such self-interacting dark matter (SIDM) models are a compelling alternative to collisionless, cold dark matter (CDM). SIDM models are typically characterized by a cross section per unit mass $\sigma/m$, which determines whether the inner regions of DM halos thermalize into constant-density cores or retain CDM-like cusps. However, theories of multi-component dark sectors motivate a more general formulation of SIDM. Here, we suggest that a fraction $f_{\rm SIDM}$ of the DM self-interacts appreciably on halo scales, while the remainder is collisionless; we refer to this scenario as fractional self-interacting dark matter (fSIDM). We study the case where the SIDM \& CDM species do not appreciably interact with each other and the SIDM component remains in the core-forming phase of gravothermal evolution. We derive the Jeans equation governing fSIDM systems, accounting for the adiabatic gravitational backreaction of the SIDM \& CDM components on each other. We validate our predictions against novel two-species $N$-body simulations run with \textsc{GIZMO}, finding that halo density and velocity dispersion profiles agree at the $\lesssim 10\%$ level. We show that inner halo structure is sensitive to both $f_{\mathrm{\rm SIDM}}$ and $\sigma/m$. In particular, for $f_{\rm SIDM} \lesssim 0.6$ ($f_{\rm SIDM} \gtrsim 0.6$) the logarithmic slope of the total density profile at $100~\mathrm{pc}$ is steeper (shallower) than $-1/2$; thus, varying $f_{\rm{SIDM}}$ yields inner density profiles that smoothly interpolate between cored and cuspy solutions. Using this framework, we recast an SIDM bound from the inner density of the Draco dwarf galaxy to a conservative two-dimensional fSIDM constraint, finding that upper limits on $\sigma/m$ based on core formation vanish for $f_{\mathrm{SIDM}}\lesssim 0.4$ at $95\%$ confidence.
\end{abstract}

\maketitle

\section{Introduction}
Almost a century after the first dynamical evidence for dark matter (DM) \citep{Zwicky1933, Zwicky1937, RubinFord1970, Rubin1980}, its nature remains one of the most pressing open problems in astrophysics and cosmology. Cosmic microwave background measurements have fixed the DM abundance at $\approx 27\%$ of the total energy density today \citep{Spergel2003, Planck2020}. Meanwhile, structure formation requires the dominant matter component to be cold and collisionless on large scales \citep{Davis1985}.

On smaller scales, the picture is less settled. Cosmological dark matter-only $N$-body simulations of cold, collisionless dark matter (CDM) predict that DM halos have nearly universal inner density profiles following the Navarro--Frenk--White (NFW) form, with $\rho \propto r^{-1}$ inner cusps \citep{NFW1996, NavarroFrenkWhite1997}. However, some dwarf and low surface brightness galaxies prefer to inhabit halos with central densities below the CDM-only NFW expectation~\cite{Flores1994, Moore1994, deBlok2010, Oman2015}, or even with central density cores\cite{Strigari2006,Newman2013,ManceraPina2024,Montes2024,Vitral2026}; related deficits have also been reported in relaxed clusters \citep{Newman2013}. These discrepancies may be explained by baryonic physics; for example, feedback from supernovae \citep{Governato2012} and active galactic nuclei \citep{Martizzi2012} can core halos in certain mass ranges~\cite{Hayashi2026}. On the other hand, DM microphysics that alters the inner structure of halos offers a compelling alternative explanation, and halo-scale measurements now have the ability to set powerful constraints on such DM properties~\cite{Nadler:2026waz}.

Self-interacting dark matter (SIDM) \citep{SpergelSteinhardt2000, KaplinghatTulinYu2016, TulinYu2018} is one such alternative. For an elastic cross section per unit mass of $\sigma/m\sim 1~{\rm cm^2\,g^{-1}}$, the inner regions of halos thermalize into constant-density cores, while the outer regions remain NFW-like. The size of the cored region is set by the radius within which particles scatter once per age of the halo~\citep{Rocha2013,KaplinghatTulinYu2016}. This radius depends on $\sigma/m$, which naturally leads to diversity in halo structure for velocity-dependent cross sections. The core formation process can be modeled analytically, using the isothermal Jeans formalism, which has proven to accurately capture the results of full numerical simulations of SIDM~\citep{Robertson2021}. Based on this coring effect, studies have placed upper limits on the SIDM cross section in the core-forming regime by leveraging observations of dense systems across a range of scales~\cite{Read2018,Ando:2025qtz}. These constraints have narrowed the viable range of SIDM parameter space and motivated extensions to the simplest SIDM scenarios~\cite{Huo2020,ONeil2023,Schmidt2026,Yang2025a,Yang2025b,Tran2025}. 

Here, we introduce a simple extension of SIDM in which a fraction $f_{\mathrm{SIDM}}$ of the dark matter self-interacts with elastic cross section $\sigma/m$, while the remainder behaves like CDM. Generally, any two-component dark matter halo is characterized by three interaction strengths: the self-coupling of each species and the cross coupling between them. Assuming that the cross-coupling is small, if one species has negligible self-coupling while the other has an appreciable self-coupling (so that particles scatter once per age of the halo), the system's dynamics would resemble that of fSIDM. Note that, in the limiting case where all couplings are weak enough such that no scattering takes place, any two-component DM halo with constituent particles having roughly the same mass behaves like collisionless CDM.

Such fSIDM scenarios are theoretically motivated. For example, several extensions of the Standard Model naturally give rise to multi-component dark sectors with internal dynamics of their own, such as mirror sectors~\citep{Blinnikov1983, SpergelPress1985, Gelmini1987} and asymmetric dark sectors~\citep{KaplanLutyZurek2009,Fan2013}. In addition, a subpopulation of massive compact object dark matter (e.g., primordial black holes) can effectively behave like SIDM due to gravitational interactions~\citep{Loeb2022}. The galactic effects of such fSIDM models have been studied in the limit of very small $\fsidm$ and large $\sigma/m$ using fluid and N-body simulations~\citep{Pollack2015}. More recent $N$-body studies of two-component self-interacting halos have shown that scattering between species of unequal mass drives mass segregation and a broad diversity of central densities and slopes~\citep{Yang2025a, Yang2025b}. Together, these results establish that a multi-component dark sector can leave measurable signatures on halo structure; these studies have concentrated either on the deep collapse phase or on the regime in which every component scatters. However, to our knowledge, halo evolution in the moderate $\sigma/m$ and $\fsidm$ regime without couplings between the CDM \& SIDM species has not been studied. This paper addresses this gap.

Specifically, we construct an analytic two-component framework to describe fSIDM halos. The framework is based on an isothermal Jeans equation for the interacting species, coupled gravitationally to the collisionless one. We show that this model reproduces the total density profile of fSIDM halos in the core formation stage, from two-species $N$-body simulations, to better than ten percent accuracy across fSIDM fractions, concentrations, and cross sections. To achieve this agreement, we show that it is crucial to account for the adiabatic backreaction of the two components on each other. However, in general, halo structure is sensitive to a combination of $f_{\rm SIDM}$ and $\sigma/m$, leading to a degeneracy between these parameters when analyzing halo observables. We show that this degeneracy could be broken by specifying the logarithmic inner slope of density and the total half-density radius (the radius at which the total density drop to half of its value at $100~\mathrm{pc}$). Therefore, existing SIDM bounds built from dwarf central densities can be recast as two-dimensional constraints in the $(f_{\rm SIDM},\sigma/m)$ parameter space. As a case study, we recast the Draco constraint of Read et al.~\citep{Read2018}, $\sigma/m < 0.32~{\rm cm^2\,g^{-1}}$ at $95$ percent confidence, as the $f_{\rm SIDM}=1$ edge of an exclusion region in the $(f_{\rm SIDM},\sigma/m)$ plane and show that below $\fsidm\lesssim 0.4$, the constraint on $\sigma/m$ vanishes.

The paper is organized as follows. Section~\ref{sec:theory} develops the theoretical framework: Section~\ref{sec:jeans} derives the governing equation of the interacting core from the Jeans equation and its polytropic formulation, Section~\ref{sec:adiabatic} derives the adiabatic response of the two components, and Section~\ref{sec:analytic} presents the analytical results for the inner slope, the half-density radius, and the stability scale. Section~\ref{sec:simulations} describes the simulations, including the central density evolution used to place the analysis epochs on the gravothermal clock. Section~\ref{sec:results} demonstrates the agreement between the model and the simulations, and surveys the parameter space. Section~\ref{sec:draco} applies the framework to Draco and recasts the existing bounds. We discuss potential microphysical realizations of fSIDM, implications for observables, and present our  conclusions, in Section~\ref{sec:conclusions}.

\section{Theory}
\label{sec:theory}

\subsection{Formulation of the Two-Component System}
\label{sec:jeans}

We consider an fSIDM halo of virial mass $M_{200}$ with the radial density profile of $\rho_{\rm tot}(r) = \rho_{\rm SIDM}(r) + \rho_{\rm CDM}(r)$. The relative weight of the two species is set by the SIDM mass fraction
\begin{equation}
f_{\rm SIDM} \equiv \frac{M_{\rm SIDM,200}}{M_{200}}.
\label{eq:fsidm}
\end{equation}
Thus, $M_{\rm CDM,200} = (1-f_{\rm SIDM})M_{200}$ inside the virial radius, and we define $M_{200} = (4\pi/3)R_{200}^3(200\,\rho_{\rm crit})$, so that $R_{200} = [3M_{200}/(800\pi\rho_{\rm crit})]^{1/3}$.

We construct such a model starting with the Jeans equation. For a spherically symmetric population $X$ with density $\rho_X$ and isotropic velocity dispersion $\sigma_X(r)$, in a total potential $\Phi_{\rm tot}$ under hydrostatic equilibrium, the second moment of the collisionless Boltzmann equation is~\citep{BinneyTremaine2008}
\begin{equation}
\frac{\mathrm{d}}{\mathrm{d}r}\!\left[\rho_X(r)\,\sigma_X^2(r)\right] = -\,\rho_X(r)\,\frac{\mathrm{d}\Phi_{\rm tot}}{\mathrm{d}r}.
\label{eq:jeans}
\end{equation}
The equation is agnostic to the physics that determines $\sigma_X(r)$. For a collisionless population it is a moment constraint, while for a collisional fluid it is a hydrostatic equilibrium condition with gravity balancing the pressure term $P = \rho\,\sigma^2$. Efficient elastic scattering redistributes kinetic energy and thermalizes the velocity distribution, resulting in an isothermal spherical Maxwellian distribution with a one-dimensional velocity dispersion $\sigma_0$. As a result, Eq.~\eqref{eq:jeans} becomes a hydrostatic equilibrium condition with the isothermal equation of state $P = \rho \, \sigma_0^2$. This is a polytropic relation between pressure and density, so we rewrite Eq.~\eqref{eq:jeans} in the polytropic framework to better understand its analytical properties and to solve for the density and velocity dispersion profiles.

In order to utilize the advantages that the polytropic framework has to offer, it is useful to provide a brief overview of the polytropic equation of state and its solutions~\cite{Chandrasekhar1939}. A polytrope is a self-gravitating fluid whose pressure and density obey $P = K\rho^{1+1/n}$, with polytropic constant $K$ and index $n$. For a fluid dominated by monatomic gas pressure, the polytropic index equals $n=3/2$ and the polytropic constant is simply the specific entropy $K=k_B \, T/(\mu\,m_u\,\rho^{2/3})$. Furthermore, for a fluid dominated by the radiation pressure $n=3$ and $K = a_{\rm rad} T^4/(3\rho^{4/3})$, where $a_{\rm rad} = \pi^2 k_B^4/(15\hbar^3 c^3) \simeq 7.566\times10^{-15}\,{\rm erg\,cm^{-3}\,K^{-4}}$ is the radiation constant. Hydrostatic equilibrium, $\mathrm{d}P/\mathrm{d}r = -\rho\,\mathrm{d}\Phi/\mathrm{d}r$, combined with Poisson's equation $\nabla^2\Phi = 4\pi G\rho$ for a spherically symmetric configuration, yields the second-order relation $r^{-2}\,(\mathrm{d}/\mathrm{d}r)[(r^2/\rho)\,\mathrm{d}P/\mathrm{d}r] = -4\pi G\rho$. Writing the density as $\rho(r) = \rho_0\,\theta^n(\xi)$ in terms of a central density $\rho_0$ and a dimensionless function $\theta$, and rescaling the radius as $r = a\xi$ with $a^2 = (n+1)K\rho_0^{1/n-1}/(4\pi G)$, reduces this to the Lane--Emden equation~\cite{Chandrasekhar1939},
\begin{equation}
\frac{1}{\xi^2}\frac{\mathrm{d}}{\mathrm{d}\xi}\!\left(\xi^2\frac{\mathrm{d}\theta}{\mathrm{d}\xi}\right) = -\theta^n,
\label{eq:lane_emden}
\end{equation}
with boundary conditions $\theta(0) = 1$ and $\theta'(0) = 0$. The first condition imposes $\rho(r=0)=\rho_0$, and the second condition ensures that the gravitational field vanishes at the center via $\mathrm d\Phi/ \mathrm dr (r=0) = 0$.

For an isothermal core we have $n\to\infty$, which is equivalent to the adiabatic exponent $1+1/n\to1$. Thus, the equation of state becomes $P = \rho \sigma_0^2$, with $K=\sigma_0^2$. In this limit, the $\rho_0\theta^n$ parametrization is replaced by $\rho(r) = \rho_0\,e^{-\psi(r)}$, where the dimensionless potential $\psi \equiv (\Phi - \Phi_0)/\sigma_0^2$ follows from integrating the hydrostatic equilibrium condition $\sigma_0^2\,\mathrm{d}\ln\rho/\mathrm{d}r = -\mathrm{d}\Phi/\mathrm{d}r$. Substituting into Poisson's equation and rescaling by the isothermal length $r_0 = \sigma_0/\sqrt{4\pi G\rho_0}$, with $\xi = r/r_0$, gives the Emden--Chandrasekhar equation for the isolated isothermal sphere,
\begin{equation}
\frac{1}{\xi^2}\frac{\mathrm{d}}{\mathrm{d}\xi}\!\left(\xi^2\frac{\mathrm{d}\psi}{\mathrm{d}\xi}\right) = e^{-\psi},
\label{eq:isothermal_emden}
\end{equation}
subject to $\psi(0) = \psi'(0) = 0$, similar to the boundary conditions governing the Lane-Emden equation. Unlike finite-$n$ polytropes, there is no finite radius at which the density of an isothermal sphere vanishes; $\rho$ falls off as $r^{-2}$ at large $\xi$, resulting in a divergent mass profile that must be truncated manually.

This isothermal profile describes the inner region of a self-interacting halo~\cite{KaplinghatTulinYu2016}, and the appropriate generalization for an fSIDM halo is to embed the thermalized sphere in the gravitational field of the collisionless component. The collisionless component follows an NFW profile~\cite{NavarroFrenkWhite1997}, $\rho_{\rm NFW}(r) = \rho_s/[(r/r_s)(1+r/r_s)^2]$, with enclosed mass $M_{\rm NFW}(<r) = 4\pi\rho_s r_s^3 F_{\rm NFW}(x)$, where $F_{\rm NFW}(x) \equiv \ln(1+x) - x/(1+x)$ and $x \equiv r/r_s$. Its scale radius is set by the concentration, $r_{s,{\rm CDM}} = R_{200}/c_{200}$, and the normalization $\rho_{s,{\rm CDM}}$ is fixed by enforcing $4\pi\int_0^{R_{200}}\rho_{\rm CDM}\,r^2\,\mathrm{d}r = M_{\rm CDM,200}$.

The SIDM core obeys isothermal hydrostatic equilibrium in the total potential $\Phi_{\rm tot} = \Phi_{\rm SIDM} + \Phi_{\rm CDM}$. In  the region where the SIDM component has cored, integrating $\sigma_0^2\,\nabla\ln\rho_{\rm SIDM} = -\nabla\Phi_{\rm tot}$ gives
\begin{equation}
\rho_{\rm SIDM}(r) = \rho_0 \exp\!\left[-u(r) - \frac{\Delta\Phi_{\rm CDM}(r)}{\sigma_0^2}\right],
\label{eq:rho_sidm_inner}
\end{equation}
where $\rho_0$ is the central SIDM density, $u(r) \equiv [\Phi_{\rm SIDM}(r) - \Phi_{\rm SIDM}(0)]/\sigma_0^2$ is the dimensionless SIDM self-potential, and $\Delta\Phi_{\rm CDM}(r) \equiv \Phi_{\rm CDM}(r) - \Phi_{\rm CDM}(0)$ is the external CDM potential. The CDM component deepens the gravitational well in which the SIDM component is embedded, which contracts the SIDM core. Combining Eq.~\eqref{eq:rho_sidm_inner} with Poisson's equation for the SIDM self-potential gives $u''(r) + (2/r)\,u'(r) = (4\pi G\rho_0/\sigma_0^2)\exp[-u - \Delta\Phi_{\rm CDM}/\sigma_0^2]$, with central conditions $u(0)=u'(0)=0$. In terms of the isothermal length $r_0 = \sigma_0/\sqrt{4\pi G\rho_0}$ and $\xi = r/r_0$, this yields the externally-sourced Emden-Chandrasekhar equation
\begin{equation}
\frac{1}{\xi^2}\frac{\mathrm{d}}{\mathrm{d}\xi}\!\left(\xi^2\frac{\mathrm{d}\psi_{\rm tot}}{\mathrm{d}\xi}\right)
= e^{-\psi_{\rm tot}(\xi)} + \frac{\rho_{\rm CDM}(\xi)}{\rho_0},
\label{eq:externally_sourced_emden}
\end{equation}
with $\psi_{\rm tot}(r) \equiv [\Phi_{\rm tot}(r) - \Phi_{\rm tot}(0)]/\sigma_0^2$. This generalizes Eq.~\eqref{eq:isothermal_emden}: the second term is the external CDM source, and the isothermal sphere equation is recovered as $\rho_{\rm CDM}\to0$.

\subsection{Adiabatic Response of fSIDM}
\label{sec:adiabatic}

The CDM potential entering Eq.~\eqref{eq:externally_sourced_emden} is computed via $\Delta\Phi_{\rm CDM}(r) = \int_0^r G M_{\rm CDM}(<r')/r'^2\,\mathrm{d}r'$. The CDM component, however, dynamically responds to the evolution of the SIDM component, and vice versa. In particular, as self-interactions thermalize the inner SIDM component and redistribute its mass, the total gravitational potential changes, and the CDM orbits respond adiabatically to this effect, which in turn has a backreaction on the SIDM component as well.

The response can be calculated based on conservation of adiabatic invariants~\citep{LandauLifshitz1976,Blumenthal1986}. For a particle on a nearly circular orbit of radius $r$ in a spherical potential, the radial action of the Hamilton-Jacobi theory 
\begin{equation}
    J_r = \frac{1}{2\pi}\oint p_r\,\mathrm{d}r,
    \label{eq:radial_action}
\end{equation}
vanishes and the only remaining action is the azimuthal one, i.e., the angular momentum
\begin{equation}
J_\phi = L = r\,v_{\rm c}(r) = \sqrt{G\,r\,M(<r)},
\label{eq:action}
\end{equation}
where $v_{\rm c}$ is the circular speed. When the enclosed mass changes on a timescale that is long compared to the orbital period $2\pi r/v_{\rm c}$, the orbit evolves at fixed $J_\phi$. Each CDM shell initially at radius $r_i$, enclosing total mass $M_{\rm tot,init}(<r_i)$, therefore conserves the invariant
\begin{equation}
\mathcal{I}_i = r_i\,M_{\rm tot,init}(<r_i),
\label{eq:blumenthal}
\end{equation}
and migrates to the new radius $r_i'$ at which $r_i'\,M_{\rm tot,new}(<r_i') = \mathcal{I}_i$ in the updated total potential~\cite{Blumenthal1986}. Note that $\mathcal{I}_i=J_{\phi,i}^2\,/\, G$. Mapping each shell's mass to its new radius allows us to calculate the evolved CDM profile. Qualitatively, in regions where the thermalized SIDM component remains concentrated, the CDM shells sink inward and $\rho_{\rm CDM}$ rises; and in regions where the SIDM component is cored and the enclosed mass falls, the CDM component expands. In the core-forming regime studied here, the second case dominates and the net response of the collisionless component is adiabatic \emph{expansion}. This differs from the usual adiabatic \emph{contraction} of SIDM in the presence of a baryonic potential~\cite{KaplinghatTulinYu2016}. As $r\to0$, $M_{\rm SIDM}(<r)\propto r^3\ll M_{\rm CDM}(<r)$, so Eq.~\ref{eq:blumenthal} gives
$r'=r_i/(1-f_{\rm SIDM})$ and $\rho_{\rm CDM}\to(1-f_{\rm SIDM})^3\rho_s r_s/r'$, where $\rho_s$ and $r_s$ are the NFW scale density and scale radius of the halo before interactions. Thus, in this calculation, the CDM cusp persists with a reduced amplitude.

Our use of Eq.~\eqref{eq:action}, rather than the orbit-averaged Gnedin et al.\ model~\cite{Gnedin2004}, is physically motivated. The Gnedin prescription conserves $M(<\bar r)\,r$ rather than $M(<r)\,r$, with the orbit-averaged radius tied to the instantaneous one by the relation $\bar r/R_{200} = A\,(r/R_{200})^{w}$, where $A\approx0.85$ and $w\approx0.8$ are fitted to cosmological halos undergoing contraction due to a central baryonic component. Our model has the opposite effect: self-interactions remove mass from the center which makes the CDM component predominantly expands. This in turn reduces the external CDM potential, hence reducing the isothermal pressure in the SIDM core of an fSIDM halo.

Note that equations~\eqref{eq:externally_sourced_emden} and~\eqref{eq:blumenthal} 
are mutually coupled. The source term in the former is the collisionless 
CDM density, while the adiabatic invariant of the latter is evaluated for the 
total mass profile that the SIDM component has altered. 
Therefore, the density profile for the CDM \& SIDM components cannot be 
solved in sequence. The proper approach is to solve for a 
common fixed point by Picard iteration, as discussed in detail under Appendix~\ref{sec:picard}. 

\subsection{Isothermal Jeans Model for fSIDM}
\label{sec:analytic}

We now combine the models above to develop an isothermal Jeans model for fSIDM halos. The isothermal description holds only where scattering has thermalized the DM component. This leads to a piecewise SIDM profile,
\begin{equation}
\rho_{\rm SIDM}(r) =
\begin{cases}
\rho_{\rm SIDM,in}(r), & r \le r_{\rm match},\\[2pt]
\rho_{\rm SIDM,out}(r), & r > r_{\rm match},
\end{cases}
\label{eq:piecewise_sidm}
\end{equation}
where the solution in the inner region is determined by Eq.~\eqref{eq:rho_sidm_inner} and the solution in the outer region is an NFW profile: $\rho_{\rm SIDM,out}(r) = \rho_{s,{\rm SIDM}}/[(r/r_{s,{\rm SIDM}})(1+r/r_{s,{\rm SIDM}})^2]$, where $r_{s,{\rm SIDM}} = R_{200}/c_{200}$ fixes $\rho_{s,{\rm SIDM}} = M_{\rm SIDM,200}/[4\pi r_{s,{\rm SIDM}}^3 F_{\rm NFW}(c_{200})]$. Thus, the overall solution rearranges the mass of the initial reference NFW profile.

The transition radius, $r_{\mathrm{match}}$, is the radius within which SIDM particles have on average scattered once over the halo age~\cite{KaplinghatTulinYu2016,Robertson2021}. In fSIDM systems, only the SIDM component is collisional so the SIDM density (rather than the total density) sets the scattering rate. In particular, a given SIDM particle scatters at the local rate $\Gamma(r) = \rho_{\rm SIDM}(r)\,(\sigma/m)\,\langle v_{\rm rel}\rangle$, the optical depth accumulated over the halo age is $\tau(r) = \rho_{\rm SIDM}(r)\,(\sigma/m)\,\langle v_{\rm rel}\rangle\,t_{\rm age}$, and $r_{\rm match}$ is defined by $\tau(r_{\rm match}) = 1$; equivalently, the inner halo thermalizes wherever the SIDM component's density exceeds $\rho_{\rm crit,scat} \equiv [(\sigma/m)\,\langle v_{\rm rel}\rangle\,t_{\rm age}]^{-1}$. For the thermal velocity scale, we adopt $\langle v_{\rm rel}\rangle = \sqrt{32/\pi}\,\sigma_0 \approx 3.19\,\sigma_0$.\footnote{The order unity prefactor is a convention. Note that the mean pairwise speed for a one-dimensional Maxwell--Boltzmann distribution is $(4/\sqrt{\pi})\,\sigma_0$, a factor $\sqrt{2}$ smaller than our prefactor. Thus, adopting the Maxwell--Boltzmann prefactor would return the same solution with $\sigma/m$ rescaled by $\sqrt{2}$. All $\sigma/m$ bounds quoted in this paper use our prefactor.} The two branches are joined at $r_{\mathrm{match}}$ by three conditions: (i) the SIDM density is continuous, $\rho_{\rm SIDM,in}(r_{\rm match}) = \rho_{\rm SIDM,out}(r_{\rm match})$; (ii) the SIDM mass enclosed within $r_{\mathrm{match}}$ equals that of the SIDM component of the reference NFW profile; and (iii) $\tau(r_{\mathrm{match}})\equiv \rho_{\mathrm{SIDM}}(r_{\mathrm{match}})(\sigma/m)v_{\mathrm{rel}}t_{\mathrm{age}}=1$. These fix the three unknowns $\rho_0$, $\sigma_0$, and $r_{\mathrm{match}}$. 

This procedure is initialized with the CDM 
component held at its initial NFW profile. Each pass has two stages.  Firstly, at fixed $\rho_{\rm CDM}$, we integrate  Eq.~\eqref{eq:externally_sourced_emden} outward from the center and  solve for the three unknowns $(\rho_0,\sigma_0,r_{\rm match})$ which are fixed by the  three matching conditions of Section~\ref{sec:analytic}: continuity of the SIDM density at $r_{\rm match}$, equality of the enclosed SIDM mass against that of the reference NFW profile, and $\tau(r_{\rm match})=1$. Secondly, at fixed SIDM profile, each CDM shell is migrated to the radius at which the adiabatic invariant $\mathcal{I}$ of Eq.~\eqref{eq:blumenthal} recovers its initial value in the updated total mass shell, which returns a new $\rho_{\rm CDM}$ and hence a new source term. The method stops once the largest fractional change in $\ln\rho_{\rm CDM}$ across the radial grid falls below $5\times10^{-3}$, which is reached after close to ten iterations. The converged solution determines $\rho_{\rm SIDM}(r)$ and $\rho_{\rm CDM}(r)$, and hence $\rho_{\rm tot}(r)$, together with the parameters $\rho_0$, $\sigma_0$ and $r_{\rm match}$. Appendix~\ref{sec:picard} documents the root finder, the underrelaxation and the convergence tests.

In the core, the logarithmic slope follows from the Jeans equation, $\mathrm{d}\ln\rho_{\rm SIDM}/\mathrm{d}r = -1/\sigma_0^{2}\,\mathrm{d}\Phi_{\rm tot}/\mathrm{d}r$, so that
\begin{equation}
\gamma_{\rm SIDM,in}(r) \equiv -\frac{\mathrm{d}\ln\rho_{\rm SIDM}}{\mathrm{d}\ln r} = \frac{G\,M_{\rm tot}(<r)}{r\,\sigma_0^2}.
\label{eq:inner_slope}
\end{equation}
The slope is set by the ratio of the local potential gradient to the isothermal pressure support: larger enclosed mass or smaller dispersion steepens the profile, and the gravitational effect of CDM enters through $M_{\rm tot}(<r)$. 
The isothermal core radius of the SIDM component is
\begin{equation}
  \rho_{\rm SIDM,in}(r_c)=\tfrac12\rho_0
  \;\Longleftrightarrow\;
  \psi_{\rm tot}(r_c)=\ln 2 ,
  \label{eq:rc}
\end{equation}
and the total half-density radius is
\begin{equation}
  \rho_{\rm tot}(r_{\rho,1/2})=\tfrac12\,\rho_{\rm tot}(r_{\rm ref}),
  \qquad r_{\rm ref}=r_{\rm conv}\simeq100~{\rm pc},
  \label{eq:rhalf}
\end{equation}
which is valid for $r_{\rho,1/2}>r_{\rm ref}$. We use $\rho_{\rm tot}(r_{\rho,1/2})$ rather than the central density because, for
$f_{\rm SIDM}<1$, the CDM component retains a $\rho_{\rm CDM}\propto r^{-1}$ cusp. Thus, $\rho_{\rm tot}$ diverges as $r\rightarrow 0$ (and is unresolved below $r_{\rm conv}$
in any case). For $f_{\rm SIDM}=1$ the core and half-density radii coincide as $r_{\rm ref}\to0$.

The local Jeans length of the core is set by the SIDM sound speed $c_s = \sigma_0$ and the total gravitating density:
\begin{equation}
\lambda_{J,{\rm SIDM}}(r) = \sigma_0\sqrt{\frac{\pi}{G\,\rho_{\rm tot}(r)}}.
\label{eq:jeans_length}
\end{equation}
For an isolated isothermal sphere this reduces to $\lambda_{J,0}^{\rm iso} = 2\pi r_0$ at the center. More generally, $\lambda_J(r) = 2\pi r_0\,[\rho_0/\rho_{\rm tot}(r)]^{1/2}$, with $\rho_{\rm tot}=\rho_{\rm SIDM}+\rho_{\rm CDM}$ and $\rho_{\rm SIDM}=\rho_0 e^{-\psi_{\rm tot}}$. For $f_{\rm SIDM}=1$ the Jeans length reduces to $2\pi r_0$ at $r=0$ and increases with radius as $\rho_{\rm SIDM}$ falls. For $f_{\rm SIDM}<1$, the CDM cusp makes $\rho_{\rm tot}$ diverge as $r\to0$, so $\lambda_J\to0$ there and the Jeans length must be evaluated at finite radius, e.g., at $r_{\rm ref}$ (Eq.~13). At a given radius, the CDM adds to the gravitating density and so shortens $\lambda_J$ relative to the value obtained from $\rho_{\rm SIDM}$ alone.

There are shortcomings to the polytropic formulation of fSIDM halos. It describes the quasi-isothermal, core forming phase of the SIDM component. Therefore, it does not follow the gravothermal evolution beyond the stable core phase which eventually drives it to core-collapse. Furthermore, it presumes the long mean free path regime in which the isothermal equations of state holds~\cite{KodaShapiro2011,Palubski2024} and the two species are taken to have the same particle mass and to have negligible non-gravitational coupling. Notably, we assume that the fSIDM halos are spherically symmetric, isolated, and in equilibrium, which excludes mergers, smooth accretion, and tidal forces, and we do not model baryonic components within fSIDM halos. All of these effects represent areas to generalize fSIDM models in future work.

\section{Simulations}
\label{sec:simulations}

\begin{figure}[t]
\centering
\includegraphics[width=\linewidth]{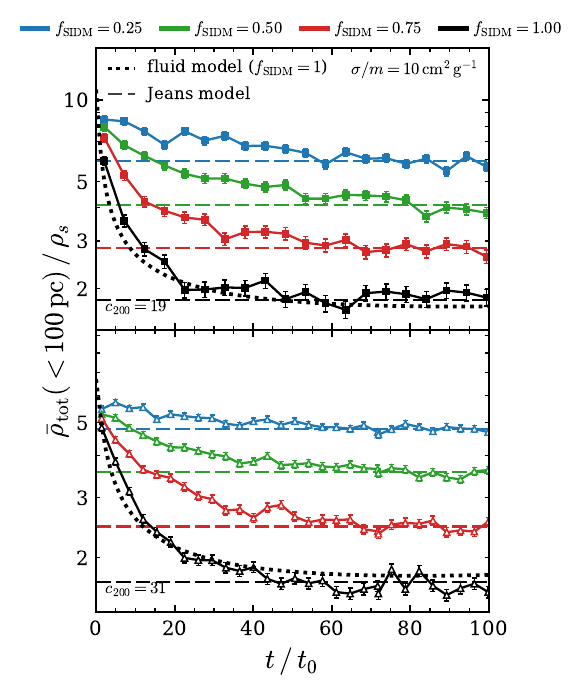}
\caption{Central density evolution of the fSIDM simulations. Each curve tracks the mean enclosed total DM density within $r_{conv}=100~{\rm pc}$, normalized by the NFW scale density $\rho_s$ of the initial halo, against time in units of the thermal relaxation time $t_0 = [\sqrt{16/\pi}\,\rho_s\,v_s\,(\sigma/m)]^{-1}$, where $v_s$ is the characteristic velocity of the initial NFW halo. Top: $c_{200}=19$; bottom: $c_{200}=31$. Color encodes $f_{\rm SIDM}=0.25$ (blue), $0.50$ (green), $0.75$ (red), and $1.00$ (black). Solid curves show the fiducial fSIDM $N$-body runs with $\sigma/m=10~{\rm cm^2\,g^{-1}}$ and the error bars show Poisson uncertainty from the evolving particle count enclosed within $100$~pc; dashed lines mark the Jeans model prediction for maximal coring phase for each curve; the black dotted line show predictions from gravothermal fluid simulations for $f_{\rm SIDM}=1$ assuming a thermal conductivity calibration constant of $0.75$~\cite{Balberg2002}.}
\label{fig:rho_central}
\end{figure}

To validate our theoretical framework, we simulate two-component fSIDM systems as isolated $N$-body halos with \textsc{GIZMO}~\cite{Hopkins2015}, utilizing a version that provides for DM self-interactions.\footnote{\url{https://github.com/ipalubski/dark-GIZMO}} Each halo we simulate is a DM-only, exponentially truncated NFW sphere of virial mass $M_{200}=1.15\times10^{9}\,M_\odot$, evolved without baryons in an open box of side $8R_{200}$ with no cosmological expansion. We study two halo concentrations, $c_{200}=19$ ($r_s\approx1.13$ kpc) and $c_{200}=31$ ($r_s\approx0.7$ kpc); these are the same halo properties explored by by Palubski et al.~\cite{Palubski2024}. Initial conditions are generated with \textsc{SpherIC}~\cite{GarrisonKimmel2013}, which samples an NFW profile and assigns velocities by Eddington inversion ~\cite{BinneyTremaine2008} of the isotropic distribution function; the resulting halo is in equilibrium to better than a percent over $1$ Gyr.

\begin{table}[t]
\centering
\setlength{\tabcolsep}{10pt}
\begin{tabular}{cc}
\toprule
Parameter & Value \\
\midrule
$M_{200}$ &  $1.15\times10^{9}\,M_\odot$\\
$c_{200}$ & $19,\ 31$ \\
$f_{\rm SIDM}$ & $0.25$,\,$0.50,\,0.75$,\,$1$ \\
$\sigma/m$ & $\{10, 50, 100\}~{\rm cm^{2}\,g^{-1}}$ \\
$N$ & $10^{6}$ \\
$\epsilon$ & $35.4~{\rm pc}$ \\
$r_{\rm conv}=2.8\,\epsilon$ & $\approx100~{\rm pc}$ \\
$\eta$ & $0.02$ \\
$\kappa$ & $0.002$ \\
\bottomrule
\end{tabular}
\caption{Numerical parameters of our fSIDM simulations. $N$ is the particle number;
$c_{200}$ the halo concentration; $f_{\rm SIDM}$ the self-interacting mass fraction;
$\sigma/m$ the self-interaction cross section per unit mass;
$\epsilon$ the gravitational softening; $r_{\rm conv}=2.8\,\epsilon$ the convergence
radius, below which  density profiles may not be converged; $\eta$ the timestep accuracy
parameter; and $\kappa$ the upper limit on the scattering probability per step. The reasoning
behind each choice is given in the text. }
\label{tab:sim_params}
\end{table}

We simulate fSIDM halos by partitioning a single
$N=10^{6}$ particle realization into CDM \& SIDM species, implemented as different particle types in \textsc{GIZMO}. We assume that CDM \& SIDM particles have the same mass. Each particle is independently assigned to a self-interacting population with probability $f_{\rm SIDM}$. Because the assignment is independent of position and  velocity, each species is an unbiased subsample of the same  distribution function: the two have identical profile shapes at $t=0$. After generating an initial NFW profile with \textsc{SpherIC} we simulate $f_{\rm SIDM}\in\{0.25,0.50,0.75, 1\}$ for each halo concentration and SIDM cross section. We list these halo parameters in Table~\ref{tab:sim_params}.

Self-interactions are implemented with the Monte Carlo scattering,  originally implemented in \textsc{Arepo}~\cite{Vogelsberger2012,Vogelsberger:2012sa,Vogelsberger:2014pda} and referred to as the  Spline method in Ref.~\cite{Palubski2024}. An interacting particle  scatters with neighboring particles of its own species at a rate set by  the local SIDM density  and by the relative velocity of the pair. The collisionless particles neither scatter nor contribute to that rate.  Collisions are assumed to be elastic and isotropic, conserving energy and momentum in the center of mass frame. The Monte Carlo treatment assumes the long mean free path regime, in which scattering events are rare and well separated, which holds for all of the runs analyzed here. We adopt a velocity independent $\sigma/m=10~ {\rm cm^2\,g^{-1}}$ as the fiducial value, and present results for  $\sigma/m=50~{\rm cm^2\,g^{-1}}$ (matching Ref.~\cite{Palubski2024})  and $\sigma/m=100~{\rm cm^2\,g^{-1}}$ in Appendix~\ref{sec:highc_deg}. Throughout, every particle has the same mass regardless of its species, and the coupling between the CDM and SIDM species is neglected, so the two interact only gravitationally.

At each simulation time step, each SIDM particle $i$ is assigned a total scattering probability $P_i=\sum_j(\sigma/m)\,W(\delta x_{ij},h_{s,i})\,(m_p/2)\,v_{{\rm rel},ij}\,\Delta t_i$, summed over its SIDM neighbors $j$, where $\sigma/m$ is the cross section per unit mass, $W$ is the cubic spline  kernel~\cite{Springel2005}, $\delta x_{ij}$ is the pair separation, $h_{s,i}$ is the self interaction smoothing length, $m_p$ is the  particle mass, $v_{{\rm rel},ij}$ is the relative speed of the pair, and $\Delta t_i$ is the timestep. The self-interaction smoothing length $h_{s,i}$ is adaptively chosen such that the kernel encloses $32$  SIDM neighbors. The smoothing length $h_{s,i}$ is independent of the gravitational softening $\epsilon$; the latter is held fixed at $35.4$~pc for both species, since  Ref.~\cite{Palubski2024} demonstrate that an adaptive $h_g$ leads to artificial numerical heating in the inner halo.

The choice of numerical parameters in our simulations are collected in Table~\ref{tab:sim_params}. For the cubic spline kernel, the softened force becomes exactly Newtonian at $2.8\,\epsilon$~\cite{Springel2005}, so we take $r_{\rm conv}=2.8\,\epsilon\approx100$~pc as the innermost radius at which the force is fully resolved. We restrict all profile comparisons to $r>r_{\rm conv}$ and evaluate the inner slope and the inner density at this radius. Applying the same softening to the SIDM \& CDM particles guarantees that any difference between them is purely collisional in origin and not an artifact of force resolution.

We use an adaptive timestep under which each particle is advanced with $\Delta t_i=\sqrt{2\,\eta\,\epsilon/|\mathbf{a}_i|}$, where $\mathbf{a}_i$ is its gravitational acceleration and the accuracy parameter $\eta$ fixes the fraction of the softening length a particle may traverse in one step; we use the \textsc{GIZMO} default $\eta=0.02$. Acceleration in the core is large and orbital periods are shorter than elsewhere in the halo. As a result, time steps are shortest in the inner halo, which prevents energy errors from accumulating into a spurious heating term that would mimic core formation. The spline method gives each particle one scattering trial per timestep, so any additional collision within that step would be lost and thermalization would be underestimated unless $P_i\ll1$. Therefore, we cap $P_i$ at $\kappa=0.002$, following Ref.~\cite{Palubski2024}, which shortens the timestep wherever the local rate would exceed this bound.

\begin{figure*}[t]
\centering
\begin{subfigure}{0.5\textwidth}
\centering
\includegraphics[width=\linewidth]{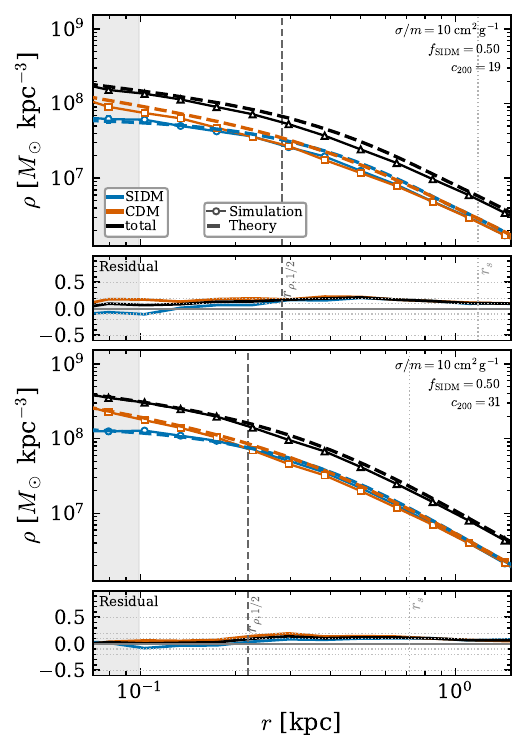}
\caption{}
\label{fig:density_f50}
\end{subfigure}%
\begin{subfigure}{0.5\textwidth}
\centering
\includegraphics[width=\linewidth]{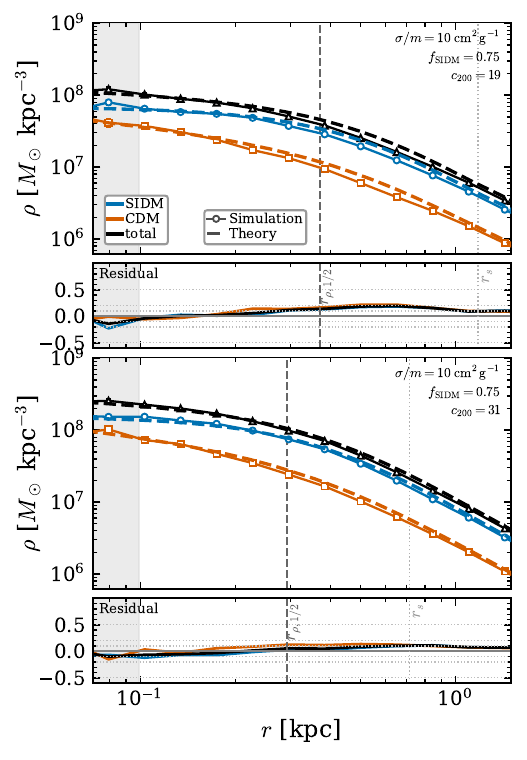}
\caption{}
\label{fig:density_f75}
\end{subfigure}
\caption{Halo density profiles for the fSIDM model at $\sigma/m=10~
{\rm cm^2\,g^{-1}}$, comparing the simulation (markers) with the two-component isothermal Jeans model including adiabatic backreaction (dashed), for (a)~$f_{\rm SIDM}=0.50$ and (b)~$f_{\rm SIDM}=0.75$. In each panel, the low-concentration halo ($c_{200}=19$) is shown on top and the high-concentration halo ($c_{200}=31$) below, both at $t/t_0\approx100$; blue,  orange, and black respectively denote the SIDM component, the CDM component, and their  sum. The narrow bottom panels show the fractional density  change $\delta\rho/\rho\equiv(\rho_{\rm theory}-\rho_{\rm sim})/\rho_{\rm  theory}$ per component, with dotted lines at $0,\pm10,\pm20,\pm50\%$ to guide the eye. The radial range is restricted to $r \le 1.5$~kpc, just beyond the low-concentration halo's scale radius, to focus on the core region where the SIDM \& CDM profiles diverge; vertical lines mark the predicted half-density radius $r_{\rm \rho,1/2}$ and the scale radius $r_s$, and the shaded band shows the region within the convergence radius $r_{\rm conv}\approx100$~pc.}
\label{fig:density_residuals}
\end{figure*}

We analyze each run at a fixed stage of its gravothermal evolution rather than at a fixed physical time, since the pace of that evolution is set by $c_{200}$ and $\sigma/m$ at fixed $M_{200}$. Figure~\ref{fig:rho_central} tracks the mean total density enclosed within $r_{\rm conv}=100$~pc, normalized by the initial NFW scale density $\rho_s$, against time in units of the thermal relaxation time $t_0=[\sqrt{16/\pi}\,\rho_s\,v_s\,(\sigma/m)]^{-1}$, the mean self scattering time at the scale radius of the initial halo \cite{Palubski2024}, where $v_s=\sqrt{4\pi G\rho_s r_s^2}$. Density profiles are measured in logarithmically spaced spherical shells about the halo center, discarding bins with fewer than five particles. Fully self-interacting halos reach their minimum central density near $t\approx100\,t_0$ and begin gravothermal collapse near $t\approx400\,t_0$ \cite{Palubski2024}; all of our runs are analyzed in the core forming phase before collapse, which the model of Section~\ref{sec:theory} describes. Thus, we analyze all of our simulation results at $t/t_0\approx100$, the stage at which a fully self-interacting halo reaches its minimum central density, for both concentrations and all cross sections. We present the density evolution results for $\sigma/m=50$ and $100~
{\rm cm^2\,g^{-1}}$ in Appendix~\ref{sec:fsidm_sigma}.

To verify our simulation predictions against the general SIDM literature, we also compare the central density evolution of the runs with $\fsidm=1$ to spherically symmetric fluid simulations of the main halo according to the procedure in Refs.~\cite{Zhong2023TheHaloes,Feng2025DarkDots}.\footnote{The fluid simulation code we use can be found at the following link: \href{https://github.com/ymzhong/gravothermal}{https://github.com/ymzhong/gravothermal}.} The dashed black curve and the N-body simulation points in Figure~\ref{fig:rho_central} agree with each to within $\lesssim 20\%$ over the entire range of plotted times.

\section{Results}
\label{sec:results}

This section compares the two-component polytropic model of Section~\ref{sec:theory} with the N-body simulations of Section~\ref{sec:simulations}, and demonstrates broad agreement between the two. We then evaluate our Jeans model across fSIDM parameter space and demonstrate how halo properties respond to changes in $\fsidm$ and $\sigma/m$.

\subsection{Comparison of Simulated and Jeans Model fSIDM Density Profiles}

Figure~\ref{fig:density_residuals} compares our Jeans model predictions and isolated $N$-body runs at the benchmark cross section of $\sigma/m = 10~{\rm cm^2\,g^{-1}}$, for $f_{\rm SIDM} = 0.5$ and $0.75$. We focus on the inner $1.5$~kpc, where the SIDM and CDM profiles most clearly differ. For $r > r_{\rm conv} \approx 100$~pc, the analytically-predicted total density profiles match the simulated profiles to within $\approx 10\%$ for both fractions and both halo concentrations. Appendix~\ref{sec:fsidm_sigma} shows analogous comparisons for $f_{\rm SIDM} = 0.50$ and $0.75$ with $\sigma/m = 50$ and $100~{\rm cm^2\,g^{-1}}$, which yield similar levels of agreement.

\begin{figure*}[!t]
\centering
\includegraphics[width=\textwidth]{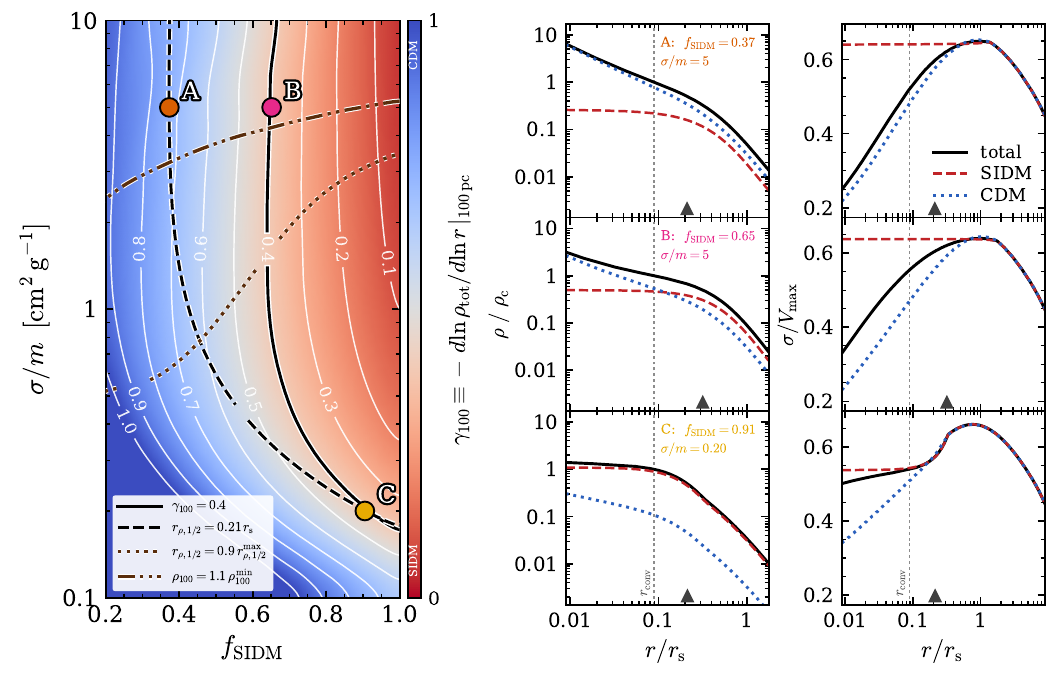}
\caption{Variation of the inner logarithmic slope with fSIDM parameters predicted by our Jeans model for the low concentration halo. Left: the inner logarithmic density slope $\gamma_{100}\equiv-\,\mathrm{d}\ln\rho_{\rm tot}/\mathrm{d}\ln r|_{100\,{\rm pc}}$ across the $(f_{\rm SIDM},\,\sigma/m)$ plane, from the cuspy CDM limit ($\gamma_{100}\to1$, blue) to cored/SIDM dominated ($\gamma_{100}\to0$, red), with white contours at fixed $\gamma_{100}$. Circles mark Case A~$(f_{\rm SIDM}, \sigma/m)=(0.39, 5)$, B~$(0.65, 5)$, and C~$(0.88, 0.2)$. The solid black line is the $\gamma_{100}=0.4$ contour through B and C, and the dashed black line is the $r_{\rho,1/2}=0.21\,r_s$ contour through A and C. The brown dotted line marks where $r_{\rho,1/2}$ reaches $90\%$ of its maximum, $r_{\rho,1/2}^{\max}$, and the brown dash-dot-dotted line marks where $\rho_{100}$ comes within $10\%$ of its minimum, $\rho_{100}^{\min}$; both extrema are reached at $t_{\rm age}\approx100\,t_0$. Right: Predicted density $\rho(r)/\rho_c$, with $\rho_c$ the total density at 100~pc (logarithmic in both axes), and one dimensional velocity dispersion $\sigma(r)/V_{\rm max}$ (logarithmic in radius only) profiles for each case, showing the total (solid), SIDM (dashed), and CDM (dotted) components. The thin grey vertical line marks $r_{\mathrm{conv}}=100$~pc for the numerical simulations, and the triangle shows the half-density radius of the total profile. Cases B and C share $\gamma_{100}$ but have different half-density radii.}
\label{fig:gamma_degeneracy}
\end{figure*}

\begin{figure*}[!t]
\centering
\includegraphics[width=\textwidth]{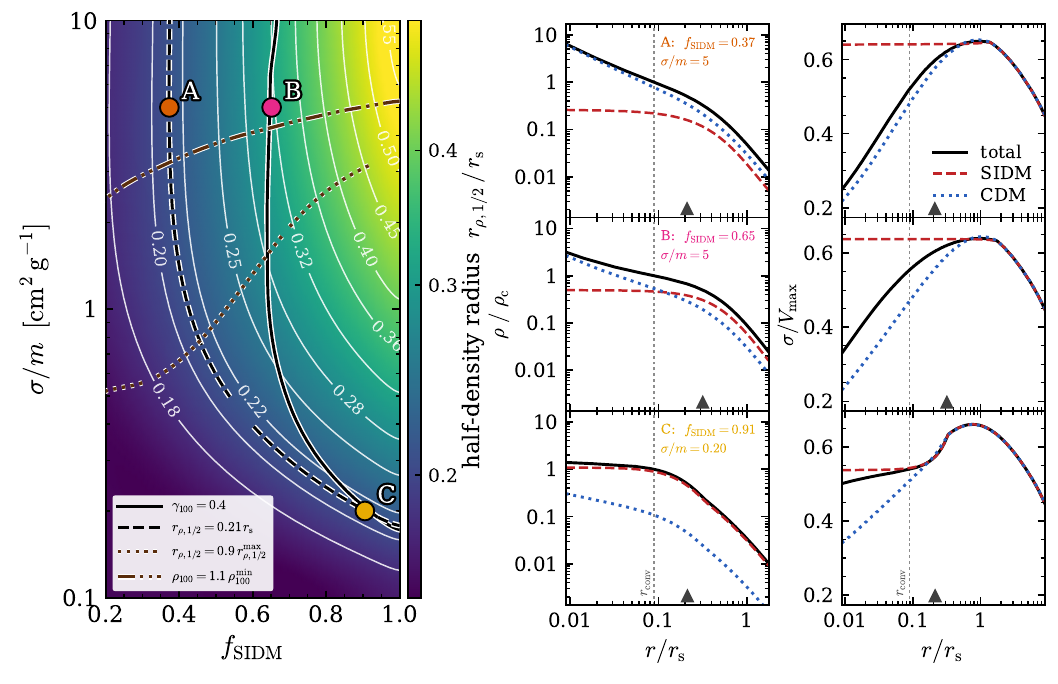}
\caption{Same as Figure~\ref{fig:gamma_degeneracy} for the half-density radius. Left: the total halo half-density radius $r_{\rho,1/2}$, the radius at which $\rho_{\rm tot}$ falls to half its value at $r_{\mathrm{ref}}=100$~pc, normalized by the initial NFW scale radius $r_s=1.13$~kpc, across the $(f_{\rm SIDM},\,\sigma/m)$ plane for the low concentration halo. Circles, black lines, and brown lines mark the same cases, contours, and reference lines as in Figure~\ref{fig:gamma_degeneracy}. Right: density and velocity dispersion profiles predicted by our Jeans model for each case, analogous to Figure~\ref{fig:gamma_degeneracy}. Cases A and C lie on the $r_{\rho,1/2}=0.21\,r_s$ ($240$~pc) contour and share a half-density radius, although their inner slopes differ. The two black contours intersect only at Case C.}
\label{fig:rcore_degeneracy}
\end{figure*}

In an fSIDM halo, the SIDM component thermalizes and develops an isothermal core, while the collisionless component retains its NFW cusp. Therefore, the total inner density profile is a combination of a cored SIDM component carrying a fraction $f_{\rm SIDM}$ of the total mass and a cuspy CDM component carrying the rest. These profiles are coupled: the CDM deepens the potential in which the SIDM component settles in hydrostatic equilibrium, pulling the SIDM core more towards the center and increasing its density, while the CDM component expands adiabatically as the SIDM core evolves, which in turn softens its inner cusp by reducing the total inner logarithmic density slope $\gamma=-\mathrm{d}\log \rho_{\mathrm{tot}}/\mathrm{d}\log r$. Here we almost entirely use $\gamma_{100} \equiv \gamma (100\mathrm{\,pc})$. Raising $f_{\rm SIDM}$ places more mass in the SIDM component, which results in a stronger adiabatic effect, makes the inner CDM cusp shallower, and decreasing $\gamma$. Thus, the inner slope of the total (SIDM plus CDM) density profile falls monotonically as $\fsidm$ increases, crossing $\gamma_{100}=0.5$ near $f_{\rm SIDM}\approx0.6$ for $\sigma/m \gtrsim 1~\mathrm{\,cm^2\,g^{-1}}$.

\subsection{Predictions for Inner Halo Profiles}

\subsubsection{fSIDM Parameter Space Scan}

The left panels of Figures~\ref{fig:gamma_degeneracy} and~\ref{fig:rcore_degeneracy} respectively quantify how $\gamma_{100}$ and the total half-density radius $r_{\rho,1/2}$ vary across the $(f_{\rm SIDM},\sigma/m)$ plane when the age of the halo is fixed to $t_{\mathrm{age}}=\min(100\,t_0,t_{\mathrm{universe}})$, where $t_{\mathrm{universe}}=13.7~\mathrm{Gyr}$. We measure $r_{\rho,1/2}$ (Eq.~\ref{eq:rhalf}) in units of the initial scale radius $r_s$.

For $t_{\rm age} \gtrsim 20\,t_0$ ($\sigma/m \gtrsim 2~{\rm cm^2\,g^{-1}}$ for $c_{200} = 19$), the inner slope $\gamma_{100}$ is insensitive to the cross section at fixed $f_{\rm SIDM}$, varying by $\leq 0.06$ between $\sigma/m = 2$ and $10~{\rm cm^2\,g^{-1}}$. This is clearly visible in Figure~\ref{fig:rho_central}. In contrast, at $\sigma/m = 2~{\rm cm^2\,g^{-1}}$, increasing $f_{\rm SIDM}$ from 0.50 to 0.75 cuts the inner slope from $\approx 0.56$ to $\approx 0.28$, producing the nearly vertical contours seen in Figures~\ref{fig:gamma_degeneracy} and~\ref{fig:rcore_degeneracy}. Meanwhile, the half-density radius continues to expand with $\sigma/m$, by $\approx 12\%$ at $f_{\rm SIDM} = 0.75$ and $\approx 24\%$ at $f_{\rm SIDM} = 1$ over the same range.

Because $t_0 \propto 1/(\sigma/m)$, the cross section dictates how far along this evolutionary sequence a halo of fixed age has advanced; for $c_{200} = 19$, $t_{\rm age}/t_0 \approx 9.6\,(\sigma/m)/({\rm cm^2\,g^{-1}})$. To track this progress, Figures~\ref{fig:gamma_degeneracy} and~\ref{fig:rcore_degeneracy} include reference lines: the dotted lines mark where the half-density radius is within $10\%$ of its maximum ($t_{\rm age} \approx 5$--$33\,t_0$, increasing with $f_{\rm SIDM}$), and the dash-dot-dotted lines mark where the density at 100~pc is within $10\%$ of its minimum ($t_{\rm age} \approx 25$--$50\,t_0$).

Crucially, the insensitivity of $\gamma_{100}$ to cross section does not require halos to reach maximal coring. Because the total inner slope is the density-weighted average of the two components, the steeper CDM profile dominates the inner gradient. At $t_{\rm age} \approx 19\,t_0$ and $f_{\rm SIDM} = 0.75$, it contributes $\approx 75\%$ of $\gamma_{100}$, well before the SIDM core fully forms at $\approx 100\,t_0$, leaving the net slope set predominantly by the self-interacting fraction $f_{\rm SIDM}$.

Meanwhile, for $\sigma/m\lesssim~1\ {\rm cm^2\,g^{-1}}$, the cross section dependence reappears because the halo has not yet reached its maximal core stage by today. In particular, for $\sigma/m\lesssim~1\ {\rm cm^2\,g^{-1}}$, we have $t_{\mathrm{age}}\lesssim 10t_0$ for $c_{200}=19$, below the time of $\approx 20t_0$ when the inner slope loses its dependence on $\sigma/m$. For example, at $f_{\rm SIDM}=1$, the inner logarithmic slope is $\approx0.04$ (at $\sigma/m=10~{\rm cm^2\,g^{-1}}$) and $\approx0.05$ (at $\sigma/m = 3~{\rm cm^2\,g^{-1}}$) but climbs to $\approx0.7$ (at $0.1~{\rm cm^2\,g^{-1}}$). Thus, the inner halo profile responds to a combination of $\fsidm$ and $\sigma/m$ for low cross sections.

\subsubsection{Degeneracies between SIDM Fraction and Cross Section}

There is a complementarity between $\gamma_{100}$ and $r_{\rho,1/2}$ for determining the unique combination of $\sigma/m$ and $f_{\rm SIDM}$ governing the underlying properties of fSIDM halos, since they have degenerate signatures.


\newcommand{\cm}{\,{\rm cm}}
\newcommand{\g}{\,{\rm g}}
\newcommand{\cmsquaregram}{\,{\rm cm}^2\,{\rm g}^{-1}}
The right panels of Figures~\ref{fig:gamma_degeneracy} and~\ref{fig:rcore_degeneracy} show density and velocity dispersion profiles for three points in the $(f_{\rm SIDM}, \sigma/m \, [\cmsquaregram])$ parameter space: Case A at $(0.39,5)$, Case B at $(0.65,5)$, and Case C at $(0.88,0.2)$. Cases B and C lie on the same $\gamma_{100} = 0.4$ contour, marked by the solid line in the left panels of both Figures~\ref{fig:gamma_degeneracy} and~\ref{fig:rcore_degeneracy}. Although Cases B and C share the same inner slope, their half-density radii differ by $\approx50\%$, with $r_{\rho,1/2}/r_s\approx0.32$ in Case B and $\approx0.21$ in Case C. Measuring $\gamma_{100}$ alone therefore cannot distinguish these two fSIDM models. 

Conversely, Cases A and C lie on the same $r_{\rho,1/2}\approx0.21 \, r_s \approx 240$~pc contour (dashed line) but have different inner slopes, with $\gamma_{100}\approx0.72$ in Case A and $\approx0.40$ in Case C. In this case, a measurement of $r_{\rho,1/2}$ alone cannot distinguish these two fSIDM models. Note that the inner slope and contours we have used to illustrate these degeneracies intersect only for Case C, so measuring both quantities specifies $(f_{\rm SIDM},\sigma/m)$, breaking the degeneracy between $f_{\rm SIDM}$ and $\sigma/m$. This complementarity between inner slope and density measurements also holds for the high concentration halo (Appendix~\ref{sec:highc_deg}).

We conclude that, in general, a measurement of either $\gamma_{100}$ or $r_{\rho,1/2}$ for a halo of known mass and concentration determines a contour in the plane of $\fsidm$ and $\sigma/m$  rather than a single value of $\sigma/m$. A measurement of both quantities, in contrast, selects the point at which two contours intersect. Any constraint on pure SIDM derived from such a measurement can thus be recast as a constraint in this two-dimensional plane. We demonstrate this in the next section by recasting an SIDM bound derived from the velocity dispersion profile of the dwarf galaxy Draco.

\section{Recasting SIDM Limits from the Draco Dwarf Galaxy to fSIDM}
\label{sec:draco}

\begin{figure}[t]
\centering
\includegraphics[width=\linewidth]{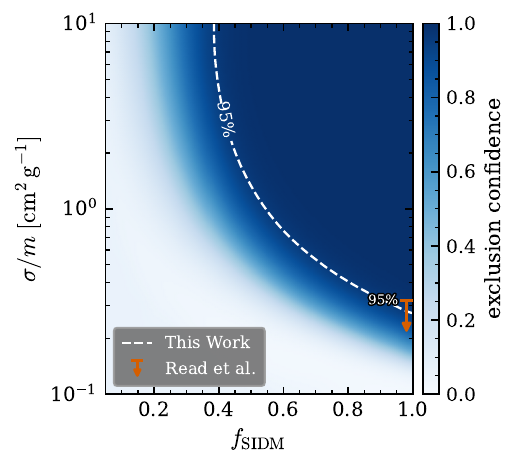}
\caption{Exclusion region in the $(f_{\rm SIDM},\sigma/m)$ plane based on recasting Draco's inferred central density. The colormap corresponds to the exclusion confidence, such that darker colors are more constrained; the dashed contour marks $95\%$ confidence, and the orange bar and arrow mark the published $f_{\rm SIDM}=1$ $95\%$ confidence limit from Read et al., $\sigma/m<0.32~{\rm cm^2\,g^{-1}}$. We assume that Draco's halo age is $t_{\rm age}=10$~Gyr and we restrict our analysis to $0.1 \le \sigma/m \le 10~{\rm cm^2\,g^{-1}}$. Below $f_{\rm SIDM}\approx0.4$, cross section constraints from Draco vanish at $95\%$ confidence.}
\label{fig:draco_exclusion}
\end{figure}

The tightest upper limit on the SIDM cross section in the core formation phase at low relative velocities comes from the dwarf spheroidal galaxy Draco. Read et al.~\cite{Read2018} inferred $\rho_{\rm DM}(150~{\rm pc}) = 2.4^{+0.5}_{-0.6}\times10^{8}\,M_\odot\,{\rm kpc^{-3}}$ ($95\%$ confidence) for Draco using the spherical Jeans model GravSphere. Their measurement is consistent with an NFW cusp given the inferred mass and concentration range of Draco's halo. Furthermore, refitting Draco's velocity dispersion profile with a cored SIDM profile constrains the core radius to $r_c \lesssim 0.36$~kpc at $99\%$ confidence. 

The core size limit is then converted to a limit on the velocity-independent SIDM cross section by postulating that the core extends to the radius where the scattering rate per particle $\Gamma(r)$ reaches a threshold $\Gamma_t$, i.e., $\sigma/m = \sqrt{\pi}\,\Gamma_t/[4\,\rho_{\rm NFW}(x)\,\sigma_v(x)]$ where $x$ is a characteristic radius. The radius $x$ and threshold $\Gamma_t$ are calibrated on SIDM simulations of Milky Way subhalos~\cite{Vogelsberger2012}, yielding $x = 10\,r_c$ and $\Gamma_t = 0.005~{\rm Gyr^{-1}}$; Appendix~\ref{sec:draco_stats} provides further details. The resulting limit is $\sigma/m < 0.32\,{\rm cm^2\,g^{-1}}$ at 95 percent confidence, quoted for the parameter space $\sigma/m \lesssim 10~{\rm cm^2\,g^{-1}}$ to ensure that halos remain in the core-forming phase; greater $\sigma/m$ values could result in denser inner SIDM cores which would alter the constraints. We will use the density profile constraint, which is reported at $95$ percent confidence, to constrain fSIDM. In addition, we will compare to the $95$ percent limit on the SIDM cross section as a reference.

To recast this bound in fSIDM parameter space, we first note that the stellar kinematics of Draco constrain the total density $\rho_{\rm tot}=\rho_{\rm SIDM}+\rho_{\rm CDM}$. In our framework, a high measured central density does not constrain the cross section on its own. Instead, it constrains a combination of $\sigma/m$ and $f_{\rm SIDM}$, and the published limit can be interpreted as the $f_{\rm SIDM}=1$ edge of an exclusion region in the $(f_{\rm SIDM},\sigma/m)$ plane. Thus, we compare the central density of Draco inferred by \citet{Read2018} with the central density predicted by our fSIDM Jeans model for Draco-like halos. Their GravSphere fit gives $\rho_{\rm DM}(150~{\rm pc})=0.24^{+0.05}_{-0.06}\,M_\odot\,{\rm pc^{-3}}$ (95 percent interval), which we denote $\rho_{\rm obs}$, together with a halo mass posterior $M_{200}=2.6^{+1.1}_{-0.8}\times10^{9}\,M_\odot$ (68 percent interval) and a flat concentration prior over the range $10<c_{200}<22$. We use these density and mass posteriors as priors for our piece-wise Gaussian exclusion statistics. 

In particular, at each point of the $(f_{\rm SIDM},\sigma/m)$ plane we solve the Jeans model of Section~\ref{sec:theory} for a halo with $t_{\rm age}=10$~Gyr and evaluate the predicted $\rho_{\rm tot}(150~{\rm pc})$; this choice of $t_{\mathrm{age}}$ is consistent with Draco's star formation history~\cite{Aparicio2001,Dolphin2002,Kinemuchi2008,Weisz2014}. Self-interactions between DM particles can only lower this density relative to the NFW cusp because, for the cross section range we study, all halos remain the core-forming phase of gravothermal evolution today. A point in fSIDM parameter space is therefore disfavored when its predicted central density falls below the measured value by more than the measurement uncertainty allows, i.e., by more than $95\%$ certainty level.

We quantify this by calculating $P[\rho_{\rm obs}>\rho_{\rm model}]$, corresponding to the fraction of the \citet{Read2018} posterior for $\rho_{\rm DM}(150~{\rm pc})$ that lies above the model prediction. Since only the median and the 95 percent interval are published, we approximate the posterior by a Gaussian with separate widths above and below the median that reproduces these three numbers. Because the prediction depends on the halo mass, we evaluate it at five halo masses spaced evenly at $z_j=-2,-1,0,1,2$ standard deviations from the median of the $M_{200}$ posterior, which we approximate by a Gaussian in $\log_{10}M_{200}$ with separate widths below and above the median, i.e., $M_{200}=(1.25,1.8,2.6,3.7,5.3)\times10^{9}\,M_\odot$, each at the highest concentration the prior allows, $c_{200}=22$, which gives the densest halo and hence most conservative bound. The exclusion confidence is the Gaussian-weighted average over these five predictions,
\begin{equation}
\begin{aligned}
C(f_{\rm SIDM},\sigma/m)&=\sum_{j=1}^{5}w_j\,P[\rho_{\rm obs}>\rho_j],\\
w_j&=\frac{e^{-z_j^2/2}}{\sum_{k}e^{-z_k^2/2}},
\end{aligned}
\label{eq:draco_C}
\end{equation}
with $w_j=(0.05,0.24,0.40,0.24,0.05)$, and we exclude a point when $C>0.95$. For a single prediction, this threshold corresponds to $\rho_{\rm tot}(150~{\rm pc})<0.19\,M_\odot\,{\rm pc^{-3}}$, the one-sided 95 percent lower limit of the measurement from Read et al. If our Jeans solver fails to find a thermalized region, the prediction reverts to an NFW density profile, which is a conservative choice for our fSIDM constraints. We restrict the domain to $0.1\le\sigma/m\le10~{\rm cm^2\,g^{-1}}$ to match Ref.~\cite{Read2018}. We also check that every combination of $\fsidm$ and $\sigma/m$ we evaluate satisfies $t_{\rm age}<400\,t_0$. Our constraint method broadly follows Ref.~\citep{Slone2023}, and Appendix~\ref{sec:draco_stats} presents additional details of each step in our procedure.

Before applying this method to fSIDM halos, we test it at $f_{\rm SIDM}=1$ against the published result. At our $95\%$ bound, our model places Draco's core at $r_c\approx0.36$~kpc, which is comparable to the $99\%$ upper limit on $r_c$ from Read et al.~\cite{Read2018}, and gives $\sigma/m<0.28~{\rm cm^2\,g^{-1}}$ at $95\%$ confidence, close to their limit of $0.32~{\rm cm^2\,g^{-1}}$. Since our Jeans model and their SIDM interaction rate constraint are independent methods, this agreement is a nontrivial check of the procedure; the residual difference is discussed in Appendix~\ref{sec:draco_stats}.

The results of our full fSIDM parameter space exclusion are shown in Figure~\ref{fig:draco_exclusion}. No cross section is excluded at $95$ percent confidence below $f_{\rm SIDM}\approx0.4$ in the $(f_{\rm SIDM},\, \sigma/m)$ parameter space. Therefore, Draco's central density does not constrain the cross section of the SIDM component unless SIDM constitutes at least forty percent of the DM in Draco's halo.

In Section~\ref{sec:results}, halos were evaluated at $t_{\rm age}=\min(100\,t_0,\,13.7~{\rm Gyr})$, which corresponds to $t_{\rm age}\approx1$--$96\,t_0$ across the plotted range for $c_{200}=19$. Draco instead has a fixed age: in this case, raising $\sigma/m$ enlarges the matching radius and decreases the central density. The predicted $\rho_{\rm tot}(150~{\rm pc})$ therefore decreases monotonically until the core reaches its largest size at $\sigma/m\approx9~{\rm cm^2\,g^{-1}}$ for a halo with $c_{200}=22$. Gravothermal collapse becomes important only for $\sigma/m\gtrsim19~{\rm cm^2\,g^{-1}}$, which we do not consider in our constraint. 

To end this section, we note several approximations underlying our results:
\begin{itemize}
    \item We construct the density posterior from its published median and $95\%$ interval~\cite{Read2018}.
    \item We evaluate the model at the densest concentration allowed by Ref.~\cite{Read2018} ($c_{200} = 22$), as their posterior does not constrain $c_{200}$, representing the most conservative choice for our bound.
    \item We compare the local density at $150$~pc rather than using the full kinematic likelihood.
    \item We fix the effective halo age at $10$~Gyr, noting that Ref.~\cite{Read2018} absorbs this quantity into their calibrated constant.
    \item The density profile shapes marginalized over by \citet{Read2018} may not fully capture profiles across the entire fSIDM parameter space.
    \item We do not model tidal stripping, which would further lower Draco's predicted central density and yield more stringent fSIDM bounds.
\end{itemize}
We leave a more detailed fSIDM analysis of Draco and similar systems to future work.

\section{Discussion \& Conclusions}
\label{sec:conclusions}

We have developed fSIDM, a two component CDM \& SIDM description of dark matter halos in which a fraction $f_{\rm SIDM}$ of the mass undergoes elastic self-interactions and the remainder is cold and collisionless. Using a novel two-component Jeans framework and N-body simulation scheme, we have demonstrated the effects of such ``polytonal'' dark sector on halo structure. Our two-component Jeans equation is based on the dimensionless polytropic Emden-Chandrasekhar formalism, in which the interacting SIDM species scatters efficiently enough to obey hydrostatic equilibrium with an isothermal equation of state, embedded in the gravitational field of the collisionless CDM component. As the SIDM component cores, it causes the CDM component to expand adiabatically; it is critical to model this backreaction in order to reproduce our three-dimensional fSIDM N-body simulation results. We find that the total density profile resulting from solving the analytic model matches our N-body simulation results within ten percent across the cross sections $\sigma/m$ and concentrations $c_{200}$ considered in this work.

When scanning across the $(f_{\rm SIDM},\sigma/m)$ plane at a fixed gravothermal evolution stage, we show that inner halo structure generally depends on both the interacting fraction and the cross section. The total halo develops a significant core if more than roughly half of its DM is self-interacting. The mapping from $\fsidm$ and $\sigma/m$ to halo density profiles is therefore degenerate. However, the inner logarithmic slope $\gamma_{100}$ and the half-density radius $r_{\rho,1/2}$ each fix a different contour in the $(f_{\rm SIDM},\sigma/m)$ plane, so measuring both can in principle break this degeneracy.

The dependence of halo structure on both $\fsidm$ and $\sigma/m$ reshapes existing SIDM constraints. In our framework, the Draco bound of Read et al.~\cite{Read2018}, $\sigma/m<0.32~{\rm cm^2\,g^{-1}}$ at 95 percent confidence, becomes an exclusion region that terminates at $f_{\mathrm{SIDM}}\approx0.4$: below this value, cross section constraints from Draco vanish in the core-forming phase. Our fSIDM framework can be used to recast measurements of halo central densities or inner logarithmic density slopes into quantitative bounds in the $(f_{\rm SIDM},\, \sigma/m)$ parameter space, rather than bounds on the $\sigma/m$ of SIDM alone, so long as halos remain in the core formation phase of gravothermal evolution.

Having shown that fSIDM leaves a distinct and measurable imprint on the dark matter halos, we end with a brief discussion of how it may arise from gravitational dynamics and hidden-sector particle physics. A simple realization of fSIDM is in the form of primordial black holes, dark compact objects, or MACHOs. Ref.~\cite{Loeb2022} demonstrated that the gravitational scattering of objects in the mass range of $M\approx10^4\,\rm{M_{\odot}}$ for the density and velocity dispersion relevant to the DM halo of the dwarf galaxies is given by $\sigma/m\simeq10~{\rm cm^{2}\,g^{-1}}\,(m/10^{4}\,\rm{M_\odot})(v/10~{\rm km\,s^{-1}})^{-4}$. There are tight bounds on this class of DM candidates from the heating of compact stellar systems in ultra-faint dwarfs~\cite{Brandt2016}; thus, these models likely reside in the low $\fsidm$ limit of our framework. 

As another example, a confining hidden SU($N$) gauge sector provides a particle physics realization in which $f_{\rm SIDM}$ is set by fundamental parameters~\cite{Boddy2014}. Such sectors can arise in string compactifications, which typically contain confining hidden gauge groups~\cite{Faraggi2002,Halverson2016}, including glueball--gluino systems in which either species can dominate the relic density~\cite{Acharya2017}, and twin copies of the visible sector whose stable baryons contribute to the DM alongside the lightest supersymmetric particle~\cite{ClemensRaby2019,ClemensRaby2020,KawamuraRaby2022}. 

The results of this work are expressed entirely in terms of $f_{\rm SIDM}$ and $\sigma/m$, so any specific model that predicts these two quantities can be placed directly on Figures~\ref{fig:gamma_degeneracy}, \ref{fig:rcore_degeneracy}, and~\ref{fig:draco_exclusion} and compared with the halo structure and the Draco bound derived here. For most of the models discussed above, that prediction has not yet been made. Determining where each model fails in the $(f_{\rm SIDM},\sigma/m)$ plane is therefore a natural step for future model-building effort. 

There are several areas for further development of our fSIDM framework. Our Jeans model can be generalized to include a joint treatment of baryonic feedback, a velocity dependent cross section, and the continuation of the two-component solution into the gravothermal collapse regime, following recent work for pure SIDM~\cite{Jiang2023,Li2026}. In addition, our framework can be used to more directly forward model observables related to halo structure, including the stellar velocity dispersion profiles of dwarf galaxies. Finally, implementing fSIDM in cosmological simulations of small-scale structure may reveal signatures beyond those studied here. Whether dark matter is a single species or a polytonal mixture, the inner regions of low mass halos remain among the most sensitive probes of its composition.

\begin{acknowledgments}
We want to thank David Spergel, Frank van den Bosch, Manoj Kaplinghat, Mariangela Lisanti, Hai-Bo Yu, and Francis-Yan Cyr-Racine for their valuable feedback and insights. The numerical simulations were carried out on the National Research Platform (NRP), supported by U.S. National Science Foundation awards CNS-1730158, ACI-1540112, ACI-1541349, OAC-1826967, OAC-2112167, CNS-2100237, and CNS-2120019. SR is supported by the Eric and Wendy Schmidt AI in Science Fellowship at UC San Diego. E.N.\ acknowledges support from the Lattimer Research Fellowship for Cross-disciplinary Explorations at UC San Diego. Claude Opus 5.5 was used to proofread the manuscript; all output was verified by the authors.
\end{acknowledgments}

\bibliographystyle{apsrev4-2}
\bibliography{bibliography}

@book{LandauLifshitz1976,
  author    = {Landau, L. D. and Lifshitz, E. M.},
  title     = {Mechanics},
  series    = {Course of Theoretical Physics},
  volume    = {1},
  edition   = {3},
  publisher = {Butterworth-Heinemann},
  address   = {Oxford},
  year      = {1976},
  isbn      = {978-0-7506-2896-9},
  note      = {Translated by J. B. Sykes and J. S. Bell}
}

@article{SpergelSteinhardt2000,
  author = {Spergel, David N. and Steinhardt, Paul J.},
  title = {Observational Evidence for Self-Interacting Cold Dark Matter},
  journal = {Phys. Rev. Lett.},
  volume = {84},
  pages = {3760},
  year = {2000},
  doi = {10.1103/PhysRevLett.84.3760},
  eprint = {astro-ph/9909386},
  archivePrefix = {arXiv},
}

@misc{Ando:2025qtz,
    author = "Ando, Shin'ichiro and Hayashi, Kohei and Horigome, Shunichi and Ibe, Masahiro and Shirai, Satoshi",
    title = "{Stringent Constraints on Self-Interacting Dark Matter Using Milky-Way Satellite Galaxies Kinematics}",
    eprint = "2503.13650",
    archivePrefix = "arXiv",
    primaryClass = "astro-ph.CO",
    month = "3",
    year = "2025"
}

@misc{Nadler:2026waz,
    author = "Nadler, Ethan O. and Rogers, Keir K. and Drlica-Wagner, Alex",
    title = "{Dark Matter Constraints from Small-Scale Cosmic Structure}",
    eprint = "2607.28564",
    archivePrefix = "arXiv",
    primaryClass = "astro-ph.CO",
    reportNumber = "FERMILAB-PUB-26-0577-PPD",
    month = "7",
    year = "2026"
}

@article{TulinYu2018,
  author = {Tulin, Sean and Yu, Hai-Bo},
  title = {Dark matter self-interactions and small scale structure},
  journal = {Phys. Rept.},
  volume = {730},
  pages = {1},
  year = {2018},
  doi = {10.1016/j.physrep.2017.11.004},
  eprint = {1705.02358},
  archivePrefix = {arXiv},
}

@article{NavarroFrenkWhite1997,
  author = {Navarro, Julio F. and Frenk, Carlos S. and White, Simon D. M.},
  title = {A Universal Density Profile from Hierarchical Clustering},
  journal = {Astrophys. J.},
  volume = {490},
  pages = {493},
  year = {1997},
  doi = {10.1086/304888},
  eprint = {astro-ph/9611107},
  archivePrefix = {arXiv},
}

@book{Chandrasekhar1939,
  author = {Chandrasekhar, Subrahmanyan},
  title = {An Introduction to the Study of Stellar Structure},
  publisher = {University of Chicago Press},
  address = {Chicago},
  year = {1939},
}

@article{KaplinghatTulinYu2016,
  author = {Kaplinghat, Manoj and Tulin, Sean and Yu, Hai-Bo},
  title = {Dark Matter Halos as Particle Colliders: Unified Solution to Small-Scale Structure Puzzles from Dwarfs to Clusters},
  journal = {Phys. Rev. Lett.},
  volume = {116},
  number = {4},
  pages = {041302},
  year = {2016},
  doi = {10.1103/PhysRevLett.116.041302},
  eprint = {1508.03339},
  archivePrefix = {arXiv},
}

@article{Robertson2021,
  author = {Robertson, Andrew and Massey, Richard and Eke, Vincent and Schaye, Joop and Theuns, Tom},
  title = {The surprising accuracy of isothermal Jeans modelling of self-interacting dark matter density profiles},
  journal = {Mon. Not. R. Astron. Soc.},
  volume = {501},
  number = {3},
  pages = {4610},
  year = {2021},
  doi = {10.1093/mnras/staa3954},
  eprint = {2009.07844},
  archivePrefix = {arXiv},
}

@article{Blumenthal1986,
  author = {Blumenthal, George R. and Faber, S. M. and Flores, Ricardo and Primack, Joel R.},
  title = {Contraction of Dark Matter Galactic Halos Due to Baryonic Infall},
  journal = {Astrophys. J.},
  volume = {301},
  pages = {27},
  year = {1986},
  doi = {10.1086/163867},
}

@article{Jiang2023,
  author = {Jiang, Fangzhou and Benson, Andrew and Hopkins, Philip F. and Slone, Oren and Lisanti, Mariangela and Kaplinghat, Manoj and Peter, Annika H. G. and Zeng, Zhichao Carton and Du, Xiaolong and Yang, Shengqi and Shen, Xuejian},
  title = {A semi-analytic study of self-interacting dark-matter haloes with baryons},
  journal = {Mon. Not. R. Astron. Soc.},
  volume = {521},
  number = {3},
  pages = {4630},
  year = {2023},
  doi = {10.1093/mnras/stad705},
  eprint = {2206.12425},
  archivePrefix = {arXiv},
}

@article{Hopkins2015,
  author  = {Hopkins, P. F.},
  title   = {A new class of accurate, mesh-free hydrodynamic simulation methods},
  journal = {Mon. Not. Roy. Astron. Soc.},
  volume  = {450},
  pages   = {53},
  year    = {2015}
}

@article{GarrisonKimmel2013,
  author  = {Garrison-Kimmel, S. and Rocha, M. and Boylan-Kolchin, M. and Bullock, J. S. and Lally, J.},
  title   = {Can feedback solve the too-big-to-fail problem?},
  journal = {Mon. Not. Roy. Astron. Soc.},
  volume  = {433},
  pages   = {3539},
  year    = {2013}
}

@article{Rocha2013,
  author  = {Rocha, M. and Peter, A. H. G. and Bullock, J. S. and Kaplinghat, M. and Garrison-Kimmel, S. and O{\~n}orbe, J. and Moustakas, L. A.},
  title   = {Cosmological simulations with self-interacting dark matter I: constant-density cores and substructure},
  journal = {Mon. Not. Roy. Astron. Soc.},
  volume  = {430},
  pages   = {81},
  year    = {2013}
}

@article{Vogelsberger2012,
  author  = {Vogelsberger, M. and Zavala, J. and Loeb, A.},
  title   = {Subhaloes in self-interacting galactic dark matter haloes},
  journal = {Mon. Not. Roy. Astron. Soc.},
  volume  = {423},
  pages   = {3740},
  year    = {2012}
}

@article{KodaShapiro2011,
  author  = {Koda, J. and Shapiro, P. R.},
  title   = {Gravothermal collapse of isolated self-interacting dark matter haloes: N-body simulation versus the fluid model},
  journal = {Mon. Not. Roy. Astron. Soc.},
  volume  = {415},
  pages   = {1125},
  year    = {2011}
}

@article{Palubski2024,
  author  = {Palubski, I. and Slone, O. and Kaplinghat, M. and Lisanti, M. and Jiang, F.},
  title   = {Numerical Challenges in Modeling Gravothermal Collapse in Self-Interacting Dark Matter Halos},
  journal = {J. Cosmol. Astropart. Phys.},
  volume  = {2024},
  number  = {09},
  pages   = {074},
  year    = {2024},
  doi     = {10.1088/1475-7516/2024/09/074},
  eprint  = {2402.12452},
  archivePrefix = {arXiv}
}

@article{Zwicky1933,
  author  = {Zwicky, F.},
  title   = {Die Rotverschiebung von extragalaktischen Nebeln},
  journal = {Helvetica Physica Acta},
  volume  = {6},
  pages   = {110--127},
  year    = {1933}
}

@article{Zwicky1937,
  author  = {Zwicky, F.},
  title   = {On the Masses of Nebulae and of Clusters of Nebulae},
  journal = {The Astrophysical Journal},
  volume  = {86},
  pages   = {217},
  year    = {1937},
  doi     = {10.1086/143864}
}

@article{RubinFord1970,
  author  = {Rubin, Vera C. and Ford, Jr., W. Kent},
  title   = {Rotation of the Andromeda Nebula from a Spectroscopic Survey of Emission Regions},
  journal = {The Astrophysical Journal},
  volume  = {159},
  pages   = {379},
  year    = {1970},
  doi     = {10.1086/150317}
}

@article{Rubin1980,
  author  = {Rubin, V. C. and Ford, Jr., W. K. and Thonnard, N.},
  title   = {Rotational Properties of 21 SC Galaxies with a Large Range of Luminosities and Radii, from NGC 4605 (R = 4kpc) to UGC 2885 (R = 122kpc)},
  journal = {The Astrophysical Journal},
  volume  = {238},
  pages   = {471--487},
  year    = {1980},
  doi     = {10.1086/158003}
}

@article{Davis1985,
  author  = {Davis, M. and Efstathiou, G. and Frenk, C. S. and White, S. D. M.},
  title   = {The Evolution of Large-Scale Structure in a Universe Dominated by Cold Dark Matter},
  journal = {The Astrophysical Journal},
  volume  = {292},
  pages   = {371--394},
  year    = {1985},
  doi     = {10.1086/163168}
}

@article{NFW1996,
  author  = {Navarro, Julio F. and Frenk, Carlos S. and White, Simon D. M.},
  title   = {The Structure of Cold Dark Matter Halos},
  journal = {The Astrophysical Journal},
  volume  = {462},
  pages   = {563},
  year    = {1996},
  doi     = {10.1086/177173}
}

@article{Spergel2003,
  author  = {Spergel, D. N. and others},
  title   = {First-Year {Wilkinson Microwave Anisotropy Probe} ({WMAP}) Observations: Determination of Cosmological Parameters},
  journal = {The Astrophysical Journal Supplement Series},
  volume  = {148},
  pages   = {175--194},
  year    = {2003},
  doi     = {10.1086/377226}
}

@article{Planck2020,
  author  = {{Planck Collaboration} and Aghanim, N. and others},
  title   = {{Planck} 2018 Results. VI. Cosmological Parameters},
  journal = {Astronomy \& Astrophysics},
  volume  = {641},
  pages   = {A6},
  year    = {2020},
  doi     = {10.1051/0004-6361/201833910}
}

@article{Blinnikov1983,
  author = {Blinnikov, S. I. and Khlopov, M. Yu.},
  title = {On Possible Effects of `Mirror' Particles},
  journal = {Sov. Astron.}, volume = {27}, pages = {371}, year = {1983},
}

@article{SpergelPress1985,
  author = {Spergel, David N. and Press, William H.},
  title = {Effect of Hypothetical, Weakly Interacting, Massive Particles on Energy Transport in the Solar Interior},
  journal = {Astrophys. J.}, volume = {294}, pages = {663}, year = {1985},
  doi = {10.1086/163336},
}

@article{Gelmini1987,
  author = {Gelmini, Graciela B. and Hall, Lawrence J. and Lin, M. J.},
  title = {What Is the Cosmion?},
  journal = {Nucl. Phys. B}, volume = {281}, pages = {726}, year = {1987},
  doi = {10.1016/0550-3213(87)90424-X},
}

@article{KaplanLutyZurek2009,
  author = {Kaplan, David E. and Luty, Markus A. and Zurek, Kathryn M.},
  title = {Asymmetric Dark Matter},
  journal = {Phys. Rev. D}, volume = {79}, pages = {115016}, year = {2009},
  doi = {10.1103/PhysRevD.79.115016},
  eprint = {0901.4117}, archivePrefix = {arXiv},
}

@article{Flores1994,
  author = {Flores, Ricardo A. and Primack, Joel R.},
  title = {Observational and Theoretical Constraints on Singular Dark Matter Halos},
  journal = {Astrophys. J. Lett.}, volume = {427}, pages = {L1}, year = {1994},
  doi = {10.1086/187350},
  eprint = {astro-ph/9402004}, archivePrefix = {arXiv},
}

@article{Moore1994,
  author = {Moore, Ben},
  title = {Evidence Against Dissipationless Dark Matter from Observations of Galaxy Haloes},
  journal = {Nature}, volume = {370}, pages = {629}, year = {1994},
  doi = {10.1038/370629a0},
}

@article{deBlok2010,
  author = {de Blok, W. J. G.},
  title = {The Core-Cusp Problem},
  journal = {Adv. Astron.}, volume = {2010}, pages = {789293}, year = {2010},
  doi = {10.1155/2010/789293},
  eprint = {0910.3538}, archivePrefix = {arXiv},
}

@article{Oman2015,
  author = {Oman, Kyle A. and others},
  title = {The Unexpected Diversity of Dwarf Galaxy Rotation Curves},
  journal = {Mon. Not. R. Astron. Soc.}, volume = {452}, pages = {3650}, year = {2015},
  doi = {10.1093/mnras/stv1504},
  eprint = {1504.01437}, archivePrefix = {arXiv},
}

@article{Newman2013,
  author = {Newman, Andrew B. and Treu, Tommaso and Ellis, Richard S. and Sand, David J.},
  title = {The Density Profiles of Massive, Relaxed Galaxy Clusters. II. Separating Luminous and Dark Matter in Cluster Cores},
  journal = {Astrophys. J.}, volume = {765}, pages = {25}, year = {2013},
  doi = {10.1088/0004-637X/765/1/25},
  eprint = {1209.1392}, archivePrefix = {arXiv},
}

@article{Governato2012,
  author = {Governato, F. and others},
  title = {Cuspy No More: How Outflows Affect the Central Dark Matter and Baryon Distribution in {$\Lambda$} Cold Dark Matter Galaxies},
  journal = {Mon. Not. R. Astron. Soc.}, volume = {422}, pages = {1231}, year = {2012},
  doi = {10.1111/j.1365-2966.2012.20696.x},
  eprint = {1202.0554}, archivePrefix = {arXiv},
}

@article{Martizzi2012,
  author = {Martizzi, Davide and Teyssier, Romain and Moore, Ben},
  title = {Cusp-Core Transformations Induced by AGN Feedback in the Progenitors of Cluster Galaxies},
  journal = {Mon. Not. R. Astron. Soc.}, volume = {420}, pages = {2859}, year = {2012},
  doi = {10.1111/j.1365-2966.2011.20149.x},
  eprint = {1112.2752}, archivePrefix = {arXiv},
}

@article{Fan2013,
  author = {Fan, JiJi and Katz, Andrey and Randall, Lisa and Reece, Matthew},
  title = {Double-Disk Dark Matter},
  journal = {Phys. Dark Univ.},
  volume = {2},
  pages = {139},
  year = {2013},
  doi = {10.1016/j.dark.2013.07.001},
  eprint = {1303.1521},
  archivePrefix = {arXiv},
}

@article{Pollack2015,
  author = {Pollack, Jason and Spergel, David N. and Steinhardt, Paul J.},
  title = {Supermassive Black Holes from Ultra-Strongly Self-Interacting Dark Matter},
  journal = {Astrophys. J.},
  volume = {804},
  number = {2},
  pages = {131},
  year = {2015},
  doi = {10.1088/0004-637X/804/2/131},
  eprint = {1501.00017},
  archivePrefix = {arXiv},
}

@article{Yang2025a,
  author = {Yang, Daneng and Tsai, Yue-Lin Sming and Fan, Yi-Zhong},
  title = {Diversifying halo structures in two-component self-interacting dark matter models via mass segregation},
  journal = {Phys. Rev. D},
  volume = {112},
  number = {8},
  pages = {083011},
  year = {2025},
  doi = {10.1103/9952-qf5l},
  eprint = {2504.02303},
  archivePrefix = {arXiv},
}

@article{Yang2025b,
  author = {Yang, Daneng and Fan, Yi-Zhong and Hou, Siyuan and Tsai, Yue-Lin Sming},
  title = {Self-Interacting Dark Matter with Mass Segregation: A Unified Explanation of Dwarf Cores and Small-Scale Lenses},
  journal = {Sci. Bull.},
  volume = {71},
  number = {6},
  pages = {1349--1356},
  year = {2026},
  doi = {10.1016/j.scib.2026.01.077},
  eprint = {2506.14898},
  archivePrefix = {arXiv},
}

@article{Gnedin2004,
  author  = {Gnedin, O. Y. and Kravtsov, A. V. and Klypin, A. A. and Nagai, D.},
  title   = {Response of Dark Matter Halos to Condensation of Baryons: Cosmological Simulations and Improved Adiabatic Contraction Model},
  journal = {Astrophys. J.},
  volume  = {616},
  pages   = {16},
  year    = {2004},
  doi     = {10.1086/424914},
  eprint  = {astro-ph/0406247},
  archivePrefix = {arXiv},
}

@book{BinneyTremaine2008,
  author    = {Binney, James and Tremaine, Scott},
  title     = {Galactic Dynamics: Second Edition},
  publisher = {Princeton University Press},
  address   = {Princeton, NJ},
  year      = {2008},
}

@article{Read2018,
  author  = {Read, J. I. and Walker, M. G. and Steger, P.},
  title   = {The case for a cold dark matter cusp in Draco},
  journal = {Mon. Not. R. Astron. Soc.},
  volume  = {481},
  pages   = {860},
  year    = {2018},
  eprint  = {1805.06934},
  archivePrefix = {arXiv},
}

@article{Springel2005,
  author  = {Springel, V.},
  title   = {The cosmological simulation code GADGET-2},
  journal = {Mon. Not. Roy. Astron. Soc.},
  volume  = {364},
  pages   = {1105},
  year    = {2005}
}

@article{Balberg2002,
  author  = {Balberg, S. and Shapiro, S. L. and Inagaki, S.},
  title   = {Self-Interacting Dark Matter Halos and the Gravothermal Catastrophe},
  journal = {Astrophys. J.},
  volume  = {568},
  pages   = {475},
  year    = {2002}
}

@article{Slone2023,
  author  = {Slone, Oren and Jiang, Fangzhou and Lisanti, Mariangela and Kaplinghat, Manoj},
  title   = {Orbital evolution of satellite galaxies in self-interacting dark matter models},
  journal = {Phys. Rev. D},
  volume  = {107},
  number  = {4},
  pages   = {043014},
  year    = {2023},
  doi     = {10.1103/PhysRevD.107.043014},
  eprint  = {2108.03243},
  archivePrefix = {arXiv},
  primaryClass  = {astro-ph.CO}
}

@misc{Li2026,
  author  = {Li, Shubo and Fischer, Moritz S. and Jia, Zixiang and Jiang, Fangzhou and Li, Ran and Yu, Hai-Bo},
  title   = {{Testing the isothermal Jeans model for self-interacting dark matter halos in the collapse phase}},
  year    = {2026},
  month   = {3},
  eprint  = {2603.01772},
  archivePrefix = {arXiv},
  primaryClass  = {astro-ph.CO}
}

@article{Nishikawa2020,
  author  = {Nishikawa, Hiroya and Boddy, Kimberly K. and Kaplinghat, Manoj},
  title   = {Accelerated core collapse in tidally stripped self-interacting dark matter halos},
  journal = {Phys. Rev. D},
  volume  = {101},
  number  = {6},
  pages   = {063009},
  year    = {2020},
  doi     = {10.1103/PhysRevD.101.063009},
  eprint  = {1901.00499},
  archivePrefix = {arXiv},
  primaryClass  = {astro-ph.GA}
}

@article{Yang2024,
  author  = {Yang, Shengqi and Jiang, Fangzhou and Benson, Andrew and Zhong, Yi-Ming and Mace, Charlie and Du, Xiaolong and Zeng, Zhichao Carton and Peter, Annika H. G. and Fischer, Moritz S.},
  title   = {A quantitative comparison between velocity dependent SIDM cross-sections constrained by the gravothermal and isothermal models},
  journal = {Mon. Not. Roy. Astron. Soc.},
  volume  = {533},
  number  = {4},
  pages   = {4007--4022},
  year    = {2024},
  doi     = {10.1093/mnras/stae2038},
  eprint  = {2305.05067},
  archivePrefix = {arXiv},
  primaryClass  = {astro-ph.CO}
}

@article{Loeb2022,
  author        = {Loeb, Abraham},
  title         = {{Effective Self-interaction of Dark Matter from Gravitational Scattering}},
  journal       = {Astrophys. J. Lett.},
  volume        = {929},
  number        = {2},
  pages         = {L24},
  year          = {2022},
  doi           = {10.3847/2041-8213/ac6591},
  eprint        = {2203.11962},
  archivePrefix = {arXiv},
  primaryClass  = {astro-ph.CO}
}

@article{Brandt2016,
  author        = {Brandt, Timothy D.},
  title         = {{Constraints on MACHO Dark Matter from Compact Stellar Systems in Ultra-Faint Dwarf Galaxies}},
  journal       = {Astrophys. J. Lett.},
  volume        = {824},
  number        = {2},
  pages         = {L31},
  year          = {2016},
  eprint        = {1605.03665},
  archivePrefix = {arXiv},
  primaryClass  = {astro-ph.GA}
}

@article{Boddy2014,
  author        = {Boddy, Kimberly K. and Feng, Jonathan L. and Kaplinghat, Manoj and Tait, Tim M. P.},
  title         = {{Self-Interacting Dark Matter from a Non-Abelian Hidden Sector}},
  journal       = {Phys. Rev. D},
  volume        = {89},
  number        = {11},
  pages         = {115017},
  year          = {2014},
  eprint        = {1402.3629},
  archivePrefix = {arXiv},
  primaryClass  = {hep-ph}
}

@article{Faraggi2002,
  author        = {Faraggi, Alon E. and Pospelov, Maxim},
  title         = {{Self-interacting dark matter from the hidden heterotic string sector}},
  journal       = {Astropart. Phys.},
  volume        = {16},
  pages         = {451},
  year          = {2002},
  eprint        = {hep-ph/0008223},
  archivePrefix = {arXiv}
}

@article{Halverson2016,
  author        = {Halverson, James and Nelson, Brent D. and Ruehle, Fabian},
  title         = {{String Theory and the Dark Glueball Problem}},
  journal       = {Phys. Rev. D},
  volume        = {95},
  number        = {4},
  pages         = {043527},
  year          = {2017},
  eprint        = {1609.02151},
  archivePrefix = {arXiv},
  primaryClass  = {hep-ph}
}

@article{Acharya2017,
  author        = {Acharya, Bobby S. and Fairbairn, Malcolm and Hardy, Edward},
  title         = {{Glueball dark matter in non-standard cosmologies}},
  journal       = {J. High Energy Phys.},
  volume        = {2017},
  number        = {07},
  pages         = {100},
  year          = {2017},
  doi           = {10.1007/JHEP07(2017)100},
  eprint        = {1704.01804},
  archivePrefix = {arXiv},
  primaryClass  = {hep-ph}
}

@article{ClemensRaby2019,
  author        = {Clemens, Herbert and Raby, Stuart},
  title         = {{Heterotic-F-theory Duality with Wilson Line Symmetry-breaking}},
  journal       = {J. High Energy Phys.},
  volume        = {2019},
  number        = {12},
  pages         = {016},
  year          = {2019},
  doi           = {10.1007/JHEP12(2019)016},
  eprint        = {1908.01913},
  archivePrefix = {arXiv},
  primaryClass  = {hep-th}
}

@article{ClemensRaby2020,
  author        = {Clemens, Herbert and Raby, Stuart},
  title         = {{Relative Scales of the GUT and Twin Sectors in an F-theory model}},
  journal       = {J. High Energy Phys.},
  volume        = {2020},
  number        = {04},
  pages         = {004},
  year          = {2020},
  doi           = {10.1007/JHEP04(2020)004},
  eprint        = {2001.10047},
  archivePrefix = {arXiv},
  primaryClass  = {hep-th}
}

@article{Schmidt2026,
  title = {Cooling, conduction, and compact objects: Gravothermal evolution of dissipative self-interacting dark matter halos},
  volume = {714},
  doi = {10.1051/0004-6361/202661917},
  journal = {Astronomy \& Astrophysics},
  author = {Schmidt, Ludwig D. and Fischer, Moritz S. and Garny, Mathias},
  year = {2026},
  pages = {A469},
  eprint = {2606.19428},
  archivePrefix = {arXiv}
}

@article{KawamuraRaby2022,
  author        = {Kawamura, Junichiro and Raby, Stuart},
  title         = {{A Right-handed neutrino portal to the hidden sector: active neutrinos and their twins in an F-theory model}},
  journal       = {J. High Energy Phys.},
  volume        = {2023},
  number        = {02},
  pages         = {239},
  year          = {2023},
  doi           = {10.1007/JHEP02(2023)239},
  eprint        = {2212.00840},
  archivePrefix = {arXiv},
  primaryClass  = {hep-ph}
}

@article{Strigari2006,
  title = {A Large Dark Matter Core in the Fornax Dwarf Spheroidal Galaxy?},
  volume = {652},
  doi = {10.1086/506381},
  number = {1},
  journal = {The Astrophysical Journal},
  author = {Strigari, Louis E. and Bullock, James S. and Kaplinghat, Manoj and Kravtsov, Andrey V. and Gnedin, Oleg Y. and Abazajian, Kevork and Klypin, Anatoly A.},
  year = {2006},
  pages = {306--312}
}

@article{ManceraPina2024,
  title = {Exploring the nature of dark matter with the extreme galaxy AGC 114905},
  volume = {689},
  doi = {10.1051/0004-6361/202450230},
  journal = {Astronomy \& Astrophysics},
  author = {Mancera Pi{\~n}a, Pavel E. and Golini, Giulia and Trujillo, Ignacio and Montes, Mireia},
  year = {2024},
  pages = {A344}
}

@article{Montes2024,
  title = {An almost dark galaxy with the mass of the Small Magellanic Cloud},
  volume = {681},
  doi = {10.1051/0004-6361/202347667},
  journal = {Astronomy \& Astrophysics},
  author = {Montes, Mireia and Trujillo, Ignacio and Karunakaran, Ananthan and Infante-Sainz, Ra{\'u}l and Spekkens, Kristine and Golini, Giulia and Beasley, Michael and Cebri{\'a}n, Maria and Chamba, Nushkia and D'Onofrio, Mauro and Kelvin, Lee and Rom{\'a}n, Javier},
  year = {2024},
  pages = {A15}
}

@article{Vitral2026,
  title = {HSTPROMO Internal Proper-motion Kinematics of Dwarf Spheroidal Galaxies. II. Velocity Anisotropy and Dark Matter Cusp Slope of Sculptor},
  volume = {998},
  doi = {10.3847/1538-4357/ae1f8a},
  number = {2},
  journal = {The Astrophysical Journal},
  author = {Vitral, Eduardo and van der Marel, Roeland P. and Sohn, Sangmo Tony and Pe{\~n}arrubia, Jorge and Patel, Ekta and Watkins, Laura L. and Libralato, Mattia and McKinnon, Kevin A. and Bellini, Andrea and del Pino, Andr{\'e}s and Bennet, Paul},
  year = {2026},
  pages = {206}
}

@article{Hayashi2026,
  title = {Cusp-to-core transition of dark matter halos across galaxy mass scales},
  volume = {78},
  doi = {10.1093/pasj/psag016},
  number = {2},
  journal = {Publications of the Astronomical Society of Japan},
  author = {Hayashi, Kohei and Kaneda, Yuka and Mori, Masao and Shinozaki, Michi},
  year = {2026},
  pages = {745--763}
}

@article{Huo2020,
  title = {The structure of dissipative dark matter halos},
  volume = {2020},
  doi = {10.1088/1475-7516/2020/06/051},
  number = {06},
  journal = {Journal of Cosmology and Astroparticle Physics},
  author = {Huo, Ran and Yu, Hai-Bo and Zhong, Yi-Ming},
  year = {2020},
  pages = {051}
}

@article{ONeil2023,
  title = {Endothermic self-interacting dark matter in Milky Way-like dark matter haloes},
  volume = {524},
  doi = {10.1093/mnras/stad1850},
  number = {1},
  journal = {Monthly Notices of the Royal Astronomical Society},
  author = {O'Neil, Stephanie and Vogelsberger, Mark and Heeba, Saniya and Schutz, Katelin and Rose, Jonah C and Torrey, Paul and Borrow, Josh and Low, Ryan and Adhikari, Rakshak and Medvedev, Mikhail V and Slatyer, Tracy R and Zavala, Jes{\'u}s},
  year = {2023},
  pages = {288--306}
}

@article{Tran2025,
  title = {Core collapse in resonant self-interacting dark matter across two decades in halo mass},
  volume = {112},
  doi = {10.1103/2p8b-qcys},
  number = {8},
  journal = {Physical Review D},
  author = {Tran, Vinh and Shen, Xuejian and Gilman, Daniel and Vogelsberger, Mark and O'Neil, Stephanie and Xiong, Donghua and Hu, Jiayi and Wu, Ziang},
  year = {2025},
  pages = {083003}
}

@article{Vogelsberger:2012sa,
  title = {Direct detection of self-interacting dark matter},
  volume = {430},
  doi = {10.1093/mnras/sts712},
  number = {3},
  journal = {Monthly Notices of the Royal Astronomical Society},
  author = {Vogelsberger, Mark and Zavala, Jesus},
  year = {2013},
  pages = {1722--1735}
}

@article{Vogelsberger:2014pda,
  title = {Dwarf galaxies in CDM and SIDM with baryons: observational probes of the nature of dark matter},
  volume = {444},
  doi = {10.1093/mnras/stu1713},
  number = {4},
  journal = {Monthly Notices of the Royal Astronomical Society},
  author = {Vogelsberger, Mark and Zavala, Jesus and Simpson, Christine and Jenkins, Adrian},
  year = {2014},
  pages = {3684--3698}
}

@article{Zhong2023TheHaloes,
  title = {The impact of baryonic potentials on the gravothermal evolution of self-interacting dark matter haloes},
  volume = {526},
  doi = {10.1093/mnras/stad2765},
  number = {1},
  journal = {Monthly Notices of the Royal Astronomical Society},
  author = {Zhong, Yi-Ming and Yang, Daneng and Yu, Hai-Bo},
  year = {2023},
  pages = {758--770}
}

@article{Aparicio2001,
  title = {The Star Formation History and Morphological Evolution of the Draco Dwarf Spheroidal Galaxy},
  volume = {122},
  doi = {10.1086/323535},
  number = {5},
  journal = {The Astronomical Journal},
  author = {Aparicio, Antonio and Carrera, Ricardo and Mart{\'i}nez-Delgado, David},
  year = {2001},
  pages = {2524--2537}
}

@article{Dolphin2002,
  title = {Numerical methods of star formation history measurement and applications to seven dwarf spheroidals},
  volume = {332},
  doi = {10.1046/j.1365-8711.2002.05271.x},
  number = {1},
  journal = {Monthly Notices of the Royal Astronomical Society},
  author = {Dolphin, A. E.},
  year = {2002},
  pages = {91--108}
}

@article{Kinemuchi2008,
  title = {The Variable Stars of the Draco Dwarf Spheroidal Galaxy: Revisited},
  volume = {136},
  doi = {10.1088/0004-6256/136/5/1921},
  number = {5},
  journal = {The Astronomical Journal},
  author = {Kinemuchi, K. and Harris, H. C. and Smith, Horace A. and Silbermann, N. A. and Snyder, L. A. and LaCluyz{\'e}, A. P. and Clark, C. L.},
  year = {2008},
  pages = {1921--1939}
}

@article{Weisz2014,
  title = {The Star Formation Histories of Local Group Dwarf Galaxies. I. {Hubble Space Telescope}/Wide Field Planetary Camera 2 Observations},
  volume = {789},
  doi = {10.1088/0004-637x/789/2/147},
  number = {2},
  journal = {The Astrophysical Journal},
  author = {Weisz, Daniel R. and Dolphin, Andrew E. and Skillman, Evan D. and Holtzman, Jon and Gilbert, Karoline M. and Dalcanton, Julianne J. and Williams, Benjamin F.},
  year = {2014},
  pages = {147}
}

@article{Elbert2018,
  title = {A Testable Conspiracy: Simulating Baryonic Effects on Self-interacting Dark Matter Halos},
  volume = {853},
  doi = {10.3847/1538-4357/aa9710},
  number = {2},
  journal = {The Astrophysical Journal},
  author = {Elbert, Oliver D. and Bullock, James S. and Kaplinghat, Manoj and Garrison-Kimmel, Shea and Graus, Andrew S. and Rocha, Miguel},
  year = {2018},
  pages = {109}
}

@misc{Feng2025DarkDots,
  author = {Feng, Wei-Xiang and Yu, Hai-Bo and Zhong, Yi-Ming},
  title = {{Dark Bondi Accretion Aided by Baryons and the Origin of JWST Little Red Dots}},
  eprint = {2506.17641},
  archivePrefix = {arXiv},
  primaryClass = {astro-ph.GA},
  year = {2025}
}

\appendix

\section{Picard Solution of the Coupled System}
\label{sec:picard}

\begin{figure*}[!p]
\centering
\begin{subfigure}{0.46\textwidth}\centering
\includegraphics[width=\linewidth]{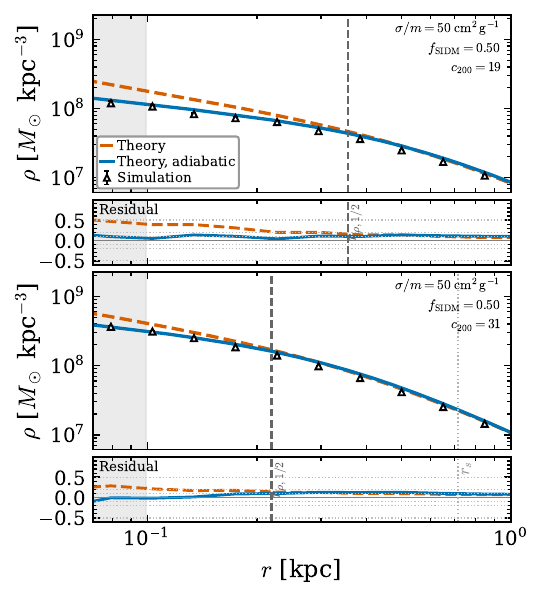}
\caption{}\label{fig:ad_f50_s50}
\end{subfigure}\hfill
\begin{subfigure}{0.46\textwidth}\centering
\includegraphics[width=\linewidth]{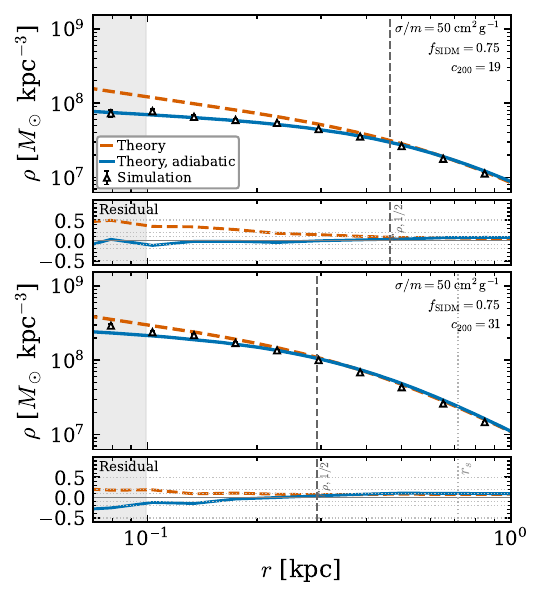}
\caption{}\label{fig:ad_f75_s50}
\end{subfigure}

\vspace{0.6em}

\begin{subfigure}{0.46\textwidth}\centering
\includegraphics[width=\linewidth]{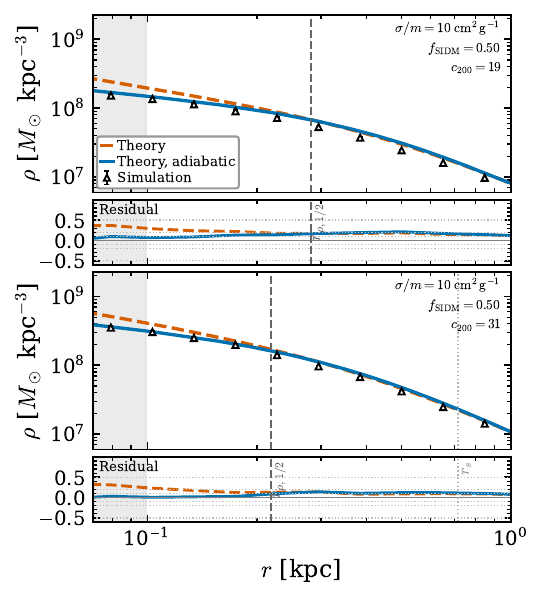}
\caption{}\label{fig:ad_f50_s10}
\end{subfigure}\hfill
\begin{subfigure}{0.46\textwidth}\centering
\includegraphics[width=\linewidth]{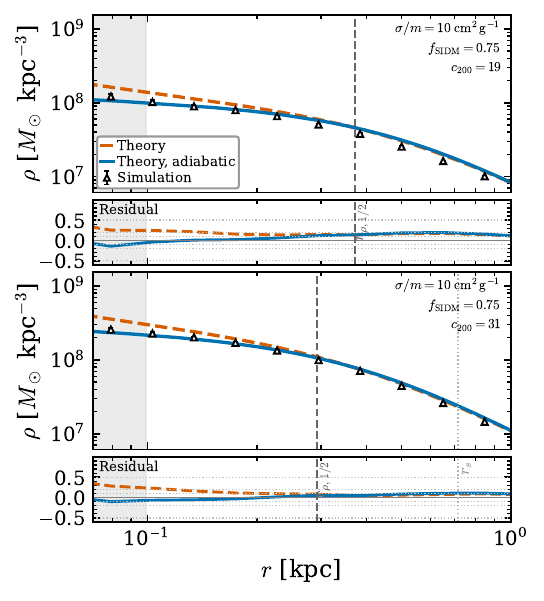}
\caption{}\label{fig:ad_f75_s10}
\end{subfigure}
\caption{Total halo density with and without the adiabatic response of the collisionless
component, across fraction and cross section, zoomed on the inner kiloparsec, where the
response is largest. Panels: (a)~$f_{\rm SIDM}=0.50$, $\sigma/m=50~{\rm cm^2\,g^{-1}}$;
(b)~$f_{\rm SIDM}=0.75$, $\sigma/m=50$; (c)~$f_{\rm SIDM}=0.50$, $\sigma/m=10$;
(d)~$f_{\rm SIDM}=0.75$, $\sigma/m=10$. Each panel stacks the low concentration halo ($c_{200}=19$; top) and the high concentration halo ($c_{200}=31$; below); all panels are analyzed at $t/t_0\approx100$, the convention of Figure~\ref{fig:density_residuals} and Appendix~\ref{sec:fsidm_sigma}. Markers: simulation total; dashed: model with the collisionless component held fixed at its initial NFW form (no adiabatic response); solid: full model including the response. The frozen CDM model overshoots the central
density in every configuration, by up to about fifty percent of the local density at
$f_{\rm SIDM}=0.75$, with the excess growing with the interacting fraction and
persisting across cross section, while the full model tracks the simulation down to the
convergence radius (shaded band). Dotted lines in the residual panels mark $0,\pm10,\pm20,\pm50\%$ deviations.}
\label{fig:adiabatic}
\end{figure*}

We document here the numerical solution of the coupled system derived in Section~\ref{sec:theory}. For a given central density $\rho_0$ and velocity dispersion $\sigma_0$, the SIDM profile follows from integrating the externally sourced Emden-Chandrasekhar equation Eq.~\eqref{eq:externally_sourced_emden}, outward from the center of the halo with the boundary conditions $u(0)=u'(0)=0$. This integration requires the CDM density, which enters the source term $\rho_{\rm CDM}(r_0\xi)/\rho_0$, and the CDM potential $\Delta\Phi_{\rm CDM}$. The CDM profile, however, is itself set by the SIDM profile through the adiabatic invariant of Eq.~\eqref{eq:blumenthal}, which result from the invariance of angular action. The CDM \& SIDM components therefore need to be solved simultaneously and must be iterated to a self-consistent solution. 

The coupled system of Eqs.~\eqref{eq:externally_sourced_emden} and~\eqref{eq:blumenthal} is solved by fixed point (Picard) iteration. We initialize the CDM component with its NFW profile. The first pass of the root finder requires a starting guess for $(\rho_0,\sigma_0,r_{\rm match})$, for which we use the solution obtained when the CDM component is held fixed at its NFW form; this guess converges robustly even at high $f_{\rm SIDM}$ and large $\sigma/m$, where a generic initial guess can fail. The root finder is initialized at $\rho_0=3\rho_s$ and $r_{\rm match}=0.03\,R_{200}$, which selects the low-density root of the matching conditions (Appendix~\ref{sec:draco_concentration}). Each pass has two stages. First, we take the CDM profile of the present iteration, which is the NFW profile on the first pass and the adiabatically updated profile on every later pass, and integrate the externally sourced Emden equation outward from the center for trial values of $\rho_0$ and $\sigma_0$. A root finder adjusts $\rho_0$, $\sigma_0$, and $r_{\rm match}$ until the three matching conditions of Section~\ref{sec:analytic} are satisfied: the SIDM density is continuous at $r_{\rm match}$, the SIDM mass enclosed within $r_{\rm match}$ equals that of the reference NFW profile, and $\tau(r_{\rm match})=1$. The search is carried out in the logarithms of the three quantities, which span several orders of magnitude across the parameter space. This gives the SIDM profile for that CDM background. Second, we update the CDM profile in response to the new SIDM profile. The SIDM solution changes the total mass enclosed within each radius, so each CDM shell, initially at radius $r_i$, is moved to the radius $r_i'$ at which $r_i'\,M_{\rm tot}(<r_i')$ equals its initial value $\mathcal{I}_i$ from Eq.~\eqref{eq:blumenthal}. Shells move outward where the SIDM core has reduced the enclosed mass and inward where it has increased it. Assigning the mass of each shell to its new radius gives the updated $\rho_{\rm CDM}$, which replaces the source term in Eq.~\eqref{eq:externally_sourced_emden} for the next pass. The updated CDM profile alters the potential in which the SIDM component is in hydrostatic equilibrium, so the SIDM profile obtained in the first stage is no longer self-consistent and must be recomputed. The two stages are therefore repeated until the CDM profile no longer changes.

Replacing the CDM profile outright with the remapped one at every pass leads to oscillations at large cross section and large $f_{\rm SIDM}$, where the backreaction is strongest. We, therefore, damp the update and take the new CDM profile to be the average of the previous profile and the remapped one. We iterate until the largest fractional change in $\ln\rho_{\rm CDM}$ across the radial grid between successive passes falls below $5\times10^{-3}$. At large $\sigma/m$ and large $f_{\rm SIDM}$ the backreaction is strong enough that a change in the CDM profile shifts enough SIDM mass to move the CDM shells by more than the original change, so successive passes overshoot the fixed point and oscillate around it. Averaging the initial and remapped profiles halves each step and restores convergence. 

Figure~\ref{fig:adiabatic} compares the model with and without the adiabatic response of the CDM component against the simulations, for $f_{\rm SIDM}=0.50$ and $0.75$ at $\sigma/m=10$ and $50~{\rm cm^2\,g^{-1}}$. When the CDM profile is held fixed at its NFW form, the model overpredicts the inner density in every case, by roughly $25$ to $35$ percent at $f_{\rm SIDM}=0.50$ and by about $50$ percent at $f_{\rm SIDM}=0.75$, with little dependence on the cross section. The model including the adiabatic response reproduces the simulated profiles down to the convergence radius. The CDM backreaction is therefore a necessary ingredient of the fSIDM Jeans model.

\section{fSIDM Density Profiles at Various Cross Sections}
\label{sec:fsidm_sigma}

\begin{figure*}[!p]
\centering
\renewcommand{\thesubfigure}{\roman{subfigure}}
\begin{subfigure}{0.46\textwidth}\centering
\includegraphics[width=\linewidth]{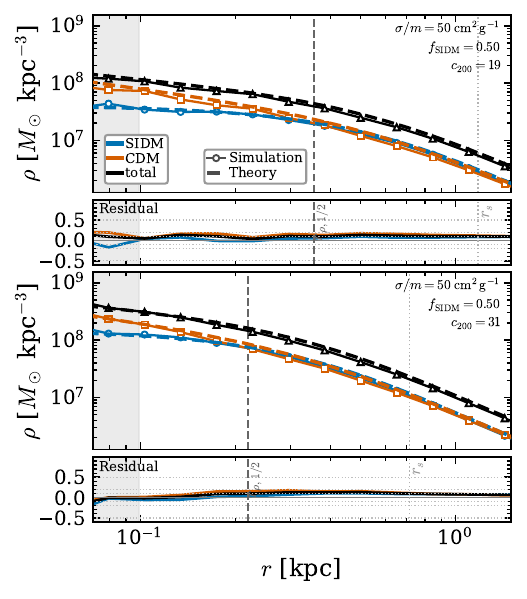}
\caption{}\label{fig:b_f50_s10}
\end{subfigure}\hfill
\begin{subfigure}{0.46\textwidth}\centering
\includegraphics[width=\linewidth]{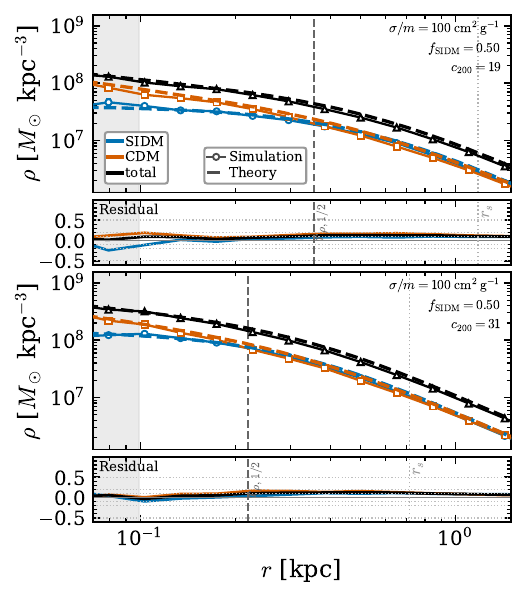}
\caption{}\label{fig:b_f50_s100}
\end{subfigure}

\vspace{0.6em}
\begin{subfigure}{0.46\textwidth}\centering
\includegraphics[width=\linewidth]{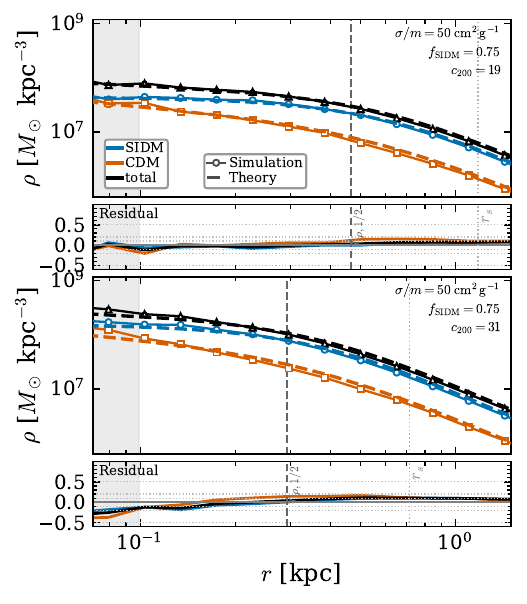}
\caption{}\label{fig:b_f75_s10}
\end{subfigure}\hfill
\begin{subfigure}{0.46\textwidth}\centering
\includegraphics[width=\linewidth]{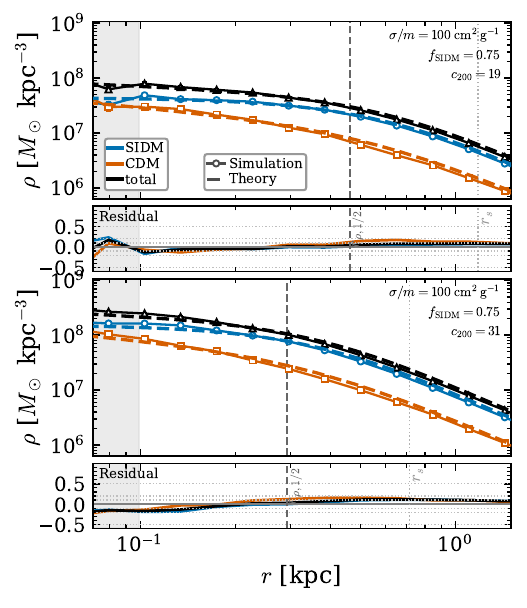}
\caption{}\label{fig:b_f75_s100}
\end{subfigure}
\caption{Density profiles and $\delta\rho/\rho$ residuals (same layout as
Figure~\ref{fig:density_residuals}: low-$c$ top, high-$c$ bottom, with the residual beneath
each density panel, in the zoom window of Figure~\ref{fig:density_residuals}). Panels:
(i)~$f_{\rm SIDM}=0.50$, $\sigma/m=50~{\rm cm^2\,g^{-1}}$;
(ii)~$f_{\rm SIDM}=0.50$, $\sigma/m=100~{\rm cm^2\,g^{-1}}$;
(iii)~$f_{\rm SIDM}=0.75$, $\sigma/m=50~{\rm cm^2\,g^{-1}}$;
(iv)~$f_{\rm SIDM}=0.75$, $\sigma/m=100~{\rm cm^2\,g^{-1}}$. Markers are the simulation
(blue SIDM, orange CDM, black total), dashed curves the adiabatic two component model;
each panel is analyzed at $t/t_0\approx 100$. The model reproduces the total profile
across this range at the $\approx 20\%$ level.}
\label{fig:fsidm_sigma}
\end{figure*}

Beyond the benchmark SIDM cross section $\sigma/m=10~{\rm cm^2\,g^{-1}}$ of the main text, Figure~\ref{fig:fsidm_sigma} extends the simulation comparison to $\sigma/m=50$ and $100~{\rm cm^2\,g^{-1}}$ at interacting fractions $f_{\rm SIDM}=0.50$ and $0.75$, for both concentrations. At fixed fraction, for a higher SIDM cross section $\sigma/m$, the central density lowers and the inner logarithmic radial change in density flattens. At fixed cross section the SIDM population at $f_{\rm SIDM}=0.75$ produces a larger core and a lower central density than at $0.50$. Furthermore, the low-$c$ halo with its larger scale radius, develops a larger core in physical units than the high-$c$ halo at the same gravothermal stage, consistent with the maps of Section~\ref{sec:results}. Our two-component Jeans model reproduces the total density to within roughly ten percent over the resolved range in every panel shown. The agreement degrades only when the accumulated scattering per particle is small, as in the weakly collisional $\sigma/m=1~{\rm cm^2\,g^{-1}}$ case, which we do not analyze here.

\begin{figure*}[t]
\centering
\includegraphics[width=\textwidth]{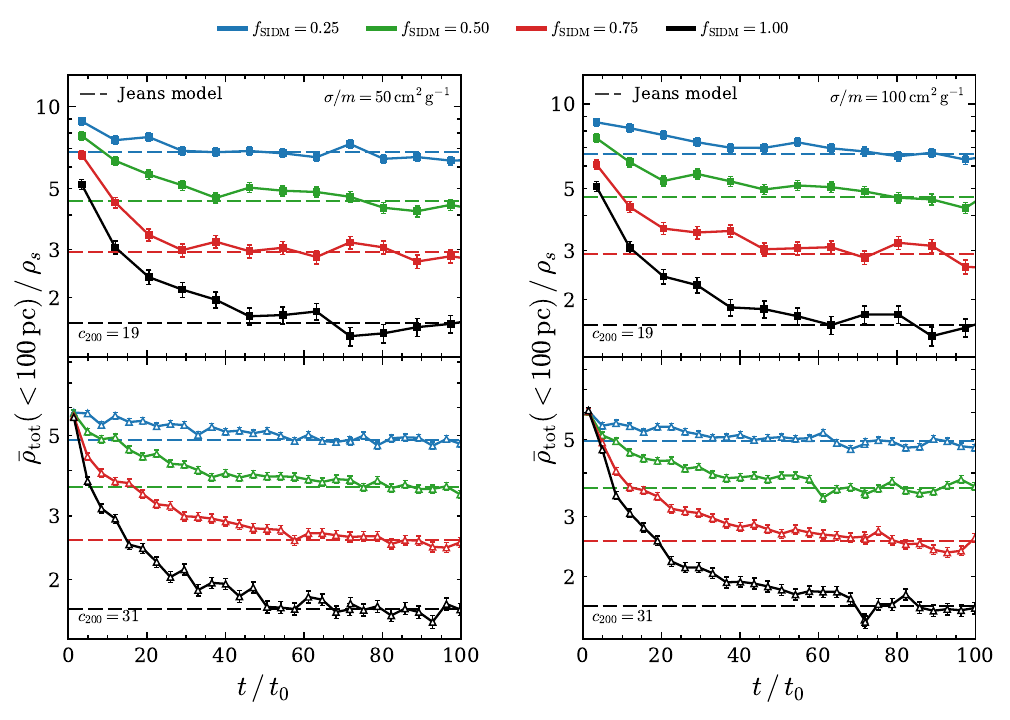}
\caption{Same as Figure~\ref{fig:rho_central} for $\sigma/m=50~{\rm cm^2\,g^{-1}}$ (left) and $\sigma/m=100~{\rm cm^2\,g^{-1}}$ (right). In each panel, the top row shows the $c_{200}=19$ halo and the bottom row the $c_{200}=31$ halo. Dashed lines mark the Jeans model prediction for maximal coring phase for each curve.}
\label{fig:rho_central_s50_s100}
\end{figure*}

Each panel is analyzed at $t/t_0\approx100$ for both halos, the stage of minimum central density of a fully self-interacting halo in Figure~\ref{fig:rho_central}, within the core forming phase that is well described by our Jeans model. Figure~\ref{fig:rho_central_s50_s100} show the central density evolution of these runs, in the format of Figure~\ref{fig:rho_central}, for $\sigma/m=50$ and $100~{\rm cm^2\,g^{-1}}$ respectively, for all four fractions and both concentrations. The dashed line mark the predictions of the Jeans model for the maximal coring phase. Across $50$ and $100~{\rm cm^2\,g^{-1}}$, the predicted densities agree to within $4\%$ for every fraction of the $c_{200}=31$ halo and to within $15\%$ for the $c_{200}=19$ halo, with the \textsc{GIZMO} simulations.

\section{High Concentration Degeneracy Maps}
\label{sec:highc_deg}

\begin{figure*}[!t]
\centering
\includegraphics[width=\textwidth]{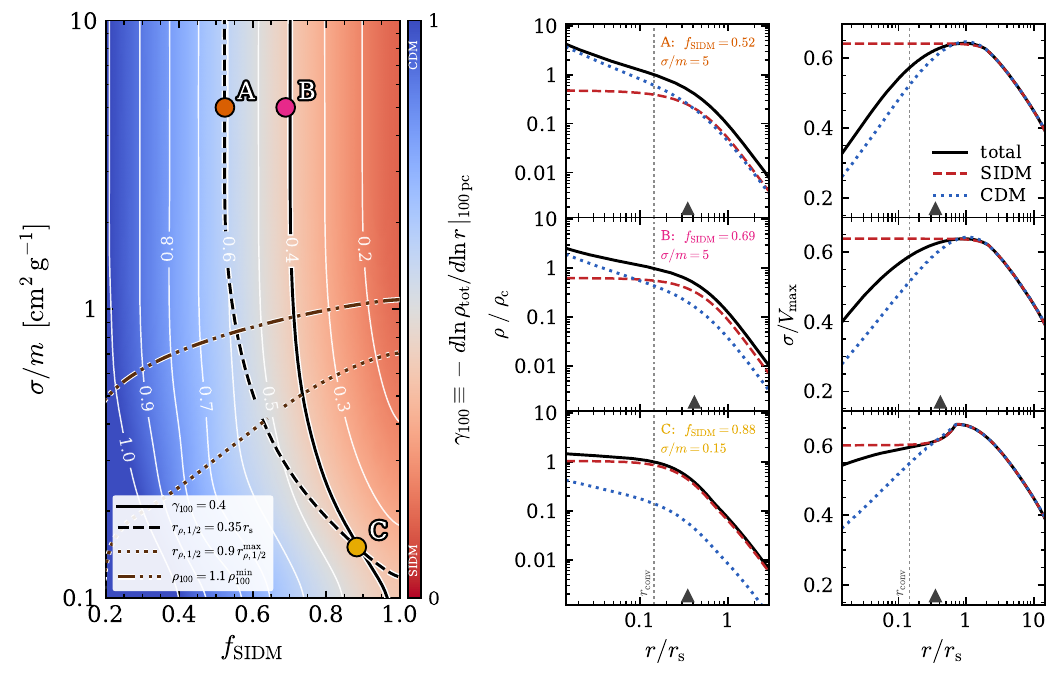}
\caption{High concentration ($c_{200}=31$) counterpart of Figure~\ref{fig:gamma_degeneracy}. Circles mark Case A~$(f_{\rm SIDM}, \sigma/m)=(0.52, 5)$, B~$(0.69, 5)$, and C~$(0.88, 0.15)$. The solid black line is the $\gamma_{100}=0.4$ contour through B and C, and the dashed black line is the $r_{\rho,1/2}=0.35\,r_s$ contour. Brown lines are as in Figure~\ref{fig:gamma_degeneracy}, with the extrema evaluated at $t_{\rm age}\approx72\,t_0$, the maximum model age for this halo. Densities are normalized to the total density at 100~pc. As in the low concentration halo, Cases B and C share $\gamma_{100}$ but have different half-density radii.}
\label{fig:gamma_degeneracy_highc}
\end{figure*}

\begin{figure*}[!t]
\centering
\includegraphics[width=\textwidth]{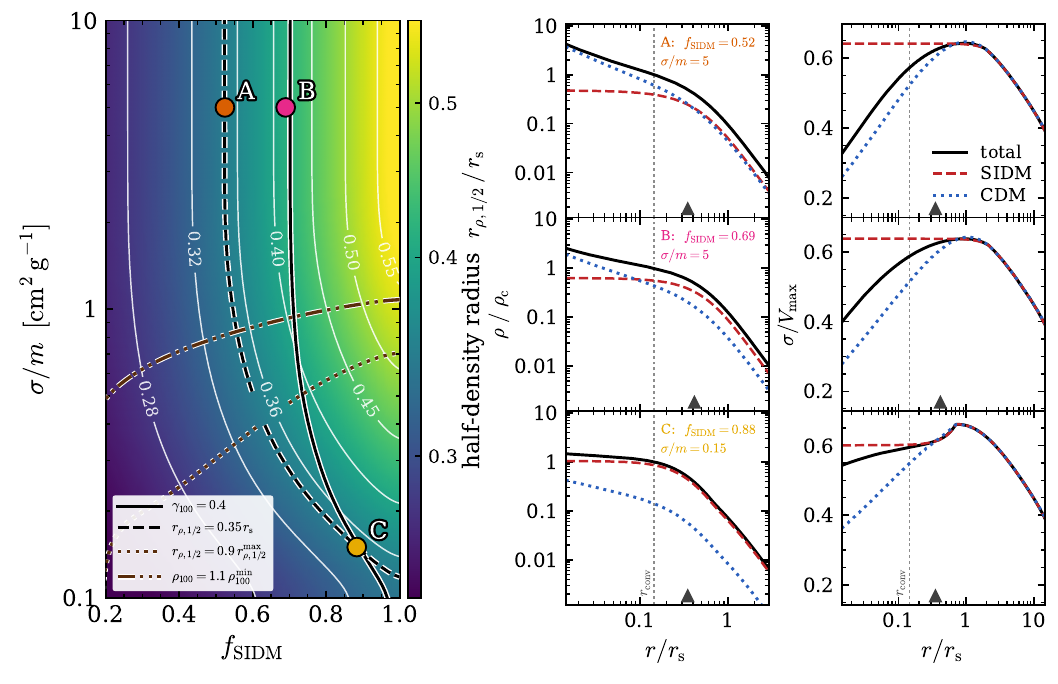}
\caption{High concentration counterpart of Figure~\ref{fig:rcore_degeneracy}, with $r_{\rho,1/2}$ normalized by this halo's initial NFW scale radius, $r_s=0.69$~kpc. Circles, black lines, and brown lines mark the same cases, contours, and reference lines as in Figure~\ref{fig:gamma_degeneracy_highc}. Cases A and C lie on the $r_{\rho,1/2}=0.35\,r_s$ ($240$~pc) contour and share a half-density radius, although their inner slopes differ. The two black contours intersect only at Case C.}
\label{fig:rcore_degeneracy_highc}
\end{figure*}

Figures~\ref{fig:gamma_degeneracy_highc} and~\ref{fig:rcore_degeneracy_highc} repeat the constructions of Figures~\ref{fig:gamma_degeneracy} and~\ref{fig:rcore_degeneracy} for the high concentration halo, with the three cases selected on the contours of the high concentration maps. For this halo, the model age above $\sigma/m\approx1.8~{\rm cm^2\,g^{-1}}$ is reduced in proportion to $1/(\sigma/m)$, so that $t_{\rm age}\approx72\,t_0$ at all larger cross sections. Since the model depends on $\sigma/m$ and $t_{\rm age}$ only through their product, every point above this cross section has the same profile at fixed $f_{\rm SIDM}$, and the contours in Figures~\ref{fig:gamma_degeneracy_highc} and~\ref{fig:rcore_degeneracy_highc} are exactly vertical there; note that the high-concentration halo reaches the maximal core phase before the low-concentration halo because gravothermal evolution proceeds more quickly for higher-concentration systems.

In Figures~\ref{fig:gamma_degeneracy} and~\ref{fig:rcore_degeneracy}, we note that Cases B and C share $\gamma_{100}=0.4$ but differ in half-density radius by $\approx20\%$, with $r_{\rho,1/2}/r_s\approx0.42$ in Case B and $\approx0.35$ in Case C. Cases A and C share $r_{\rho,1/2}\approx0.35\,r_s\approx240$~pc but have $\gamma_{100}\approx0.62$ and $\approx0.41$, respectively. As in the low concentration halo, the two contours intersect only at Case C, so the conclusions of Section~\ref{sec:results} are unchanged.

\section{Statistical Construction of the Draco Exclusion Map}
\label{sec:draco_stats}

This appendix gives the details behind the exclusion confidence of Section~\ref{sec:draco} and Figure~\ref{fig:draco_exclusion}. We then describe how we reconstruct the posterior on $\rho_{\rm DM}(150~{\rm pc})$ from its published median and $95\%$ interval, how a model prediction is turned into an exclusion confidence through the survival function of that posterior, and how the confidence is averaged over the five mass nodes of Draco's $M_{200}$ posterior at fixed $c_{200}=22$. We close with the two safeguards applied to every cell of the map.

The published measurement consists of three numbers: the posterior median $\rho_{\rm DM}(150~{\rm pc}) = 0.24\,M_\odot\,{\rm pc^{-3}}$ and the bounds of the 95 percent credible interval, $0.18$ and $0.29\,M_\odot\,{\rm pc^{-3}}$. These are three constraints on the cumulative distribution function $F$ of the posterior, namely $F(0.18)=0.025$, $F(0.24)=0.50$, and $F(0.29)=0.975$. We adopt the minimal reconstruction consistent with all three,
\begin{equation}
F(\rho) \;=\;
\begin{cases}
\Phi\!\left[(\rho-\mu)/\sigma_{\rm lo}\right], & \rho \le \mu,\\[2pt]
\Phi\!\left[(\rho-\mu)/\sigma_{\rm hi}\right], & \rho > \mu,
\end{cases}
\label{eq:draco_cdf}
\end{equation}
with $\Phi$ the standard normal distribution function and $\mu = 0.24\,M_\odot\,{\rm pc^{-3}}$. Since $\Phi(1.96)=0.975$, imposing the two interval constraints fixes the widths with no remaining freedom, $\sigma_{\rm lo} = 0.06/1.96 = 0.031$ and $\sigma_{\rm hi} = 0.05/1.96 = 0.026$ in the same units. This procedure guarantees that $F$ is continuous and monotonic, passes exactly through the three published values, and reduces to a single Gaussian when the interval is symmetric.

Let $R$ denote Draco's DM density at $150$~pc, distributed according to
Eq.~\eqref{eq:draco_cdf}, and let $\rho_{\rm model}$ be the prediction of
the fSIDM model at a given point of the $(f_{\rm SIDM},\sigma/m)$ plane
for a given halo. Within the window $\sigma/m\le10~{\rm cm^2\,g^{-1}}$,
self-interactions can only lower the central density relative to the NFW
profile, so a point is disfavored when the measured density exceeds the
prediction. The probability of this, given the measurement, is then the
survival function of the posterior,
\begin{equation}
P\!\left[R > \rho_{\rm model}\right] = 1 - F(\rho_{\rm model}) \equiv S(\rho_{\rm model}).
\label{eq:draco_surv}
\end{equation}
A prediction of $0.10\,M_\odot\,{\rm pc^{-3}}$ lies $4.5\,\sigma_{\rm lo}$
below the median and gives $S\approx1$; a prediction equal to the median
gives $S=0.5$; and a prediction denser than the measurement gives $S<0.5$ and
is never excluded. Since $F$ is monotonic, the condition $S>1-\alpha$ is
equivalent to $\rho_{\rm model}<F^{-1}(\alpha)$, so each exclusion
contour corresponds to a critical central density. This procedure yields $F^{-1}(0.05)=0.190$ and $F^{-1}(0.01)=0.169\,M_\odot\,{\rm pc^{-3}}$
for the $95\%$ and $99\%$ contours.

The exclusion confidence $C$ in Section~\ref{sec:draco} is obtained by evaluating the expectation of the survival probability, Eq.~\eqref{eq:draco_surv}, over the posterior for Draco's halo mass. We discretize this expectation using a 5-point Gauss--Hermite quadrature over the split log-normal mass posterior derived from Ref.~\cite{Read2018}:
\begin{equation}
E[g] \simeq \sum_{j=1}^{5} w_j \, g\big(M_{200}(z_j)\big),
\end{equation}
evaluated at $M_{200} = (1.25, 1.8, 2.6, 3.7, 5.3) \times 10^{9}\,M_\odot$ with weights $w_j = (0.05, 0.24, 0.40, 0.24, 0.05)$. 

We fix the halo concentration at $c_{200} = 22$, the upper boundary of the prior in Ref.~\cite{Read2018}. Because central density increases monotonically with concentration at fixed $(M_{200}, f_{\rm SIDM}, \sigma/m)$, fixing $c_{200}$ at its densest allowed value yields a conservative lower bound on the exclusion confidence (Appendix~\ref{sec:draco_concentration}).

We implement two safeguards during model evaluation:
\begin{itemize}
    \item \textbf{No-scattering fallback:} If no radius satisfies $\tau(r_{\rm match}) = 1$ within $t_{\rm age}$, the halo reverts to an uncoring NFW cusp. Since cusps maximize central density, this fallback can only reduce $C$, preventing spurious exclusions if the solver fails.
    \item \textbf{Gravothermal collapse check:} Halos are restricted to $t_{\rm age} < 400\,t_0$, marking the onset of gravothermal collapse \cite{KodaShapiro2011,Palubski2024}. At $t_{\rm age} = 10$~Gyr, all grid cells comfortably satisfy this criterion and remain on the stable core-forming branch.
\end{itemize}
Evaluating this framework at $f_{\rm SIDM} = 1$ is consistent with the published Draco bound of Ref.~\cite{Read2018} to within $15\%$ at $95\%$ confidence, validating the full calculation.

\section{Dependence of Draco Exclusion on the Halo Concentration}
\label{sec:draco_concentration}


\begin{figure*}[t]
\centering
\begin{minipage}[t]{0.48\textwidth}
\centering
\includegraphics[width=\linewidth]{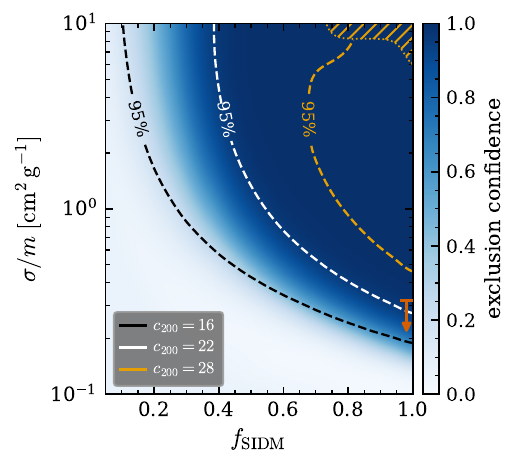}
\caption{Dependence of the Draco exclusion on the halo concentration. The colormap and the white dashed contour are the fiducial $c_{200}=22$ map of Figure~\ref{fig:draco_exclusion}. The black and orange dashed contours mark $95\%$ confidence for the same construction at $c_{200}=16$ and $28$. The hatched region at $c_{200}=28$ has no matched isothermal solution. The orange bar and arrow mark the published $f_{\rm SIDM}=1$ limit, $\sigma/m<0.32~{\rm cm^2\,g^{-1}}$.}
\label{fig:draco_c_comparison}
\end{minipage}%
\hfill%
\begin{minipage}[t]{0.48\textwidth}
\centering
\includegraphics[width=\linewidth]{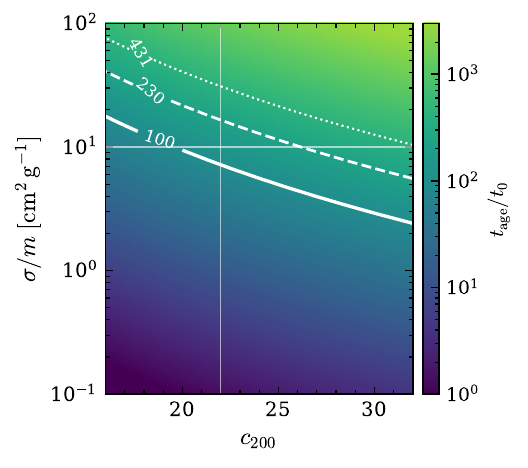}
\caption{Gravothermal stage $t_{\rm age}/t_0$ reached at $t_{\rm age}=10$~Gyr as a function of concentration and cross section, for $f_{\rm SIDM}=1$ and $M_{200}=2.6\times10^{9}\,M_\odot$. The three lines mark the largest core ($t_{\rm age}/t_0=100$), the largest cross section for which a stable matched isothermal solution exists ($230$) corresponding to the end of the stable coring phase, and the end point of the gravothermal collapse stage ($431$). The thin lines mark $c_{200}=22$ and $\sigma/m=10~{\rm cm^2\,g^{-1}}$.}
\label{fig:draco_stage_map}
\end{minipage}
\end{figure*}


The exclusion map of Section~\ref{sec:draco} is evaluated at $c_{200}=22$, the maximum value of the prior adopted by Ref.~\cite{Read2018} over the range of $10\le c_{200}\le 22$. It must be noted that below $c_{200}=16$ the NFW halo itself falls below the measured central density, so the range is bounded from below by the CDM limit. Since a more concentrated halo is denser at $150$~pc at every point of the $(f_{\rm SIDM},\sigma/m)$ plane, the maximum value of concentration excludes the least fSIDM parameter space (for a related discussion, see \citealt{Slone2023}). Here we demonstrate how the fSIDM exclusion contour varies as a function of halo concentration. 

Figure~\ref{fig:draco_c_comparison} overlays the exclusion contours for $c_{200}=16$, $22$, and $28$, computed with the construction of Appendix~\ref{sec:draco_stats} at fixed concentration. The SIDM fraction below which no cross section in the window is excluded at $95\%$ confidence is $f_{\rm SIDM}\approx0.10$, $0.40$, and $0.70$, and the $f_{\rm SIDM}=1$ edge lies at $\sigma/m=0.19$, $0.28$, and $0.46~{\rm cm^2\,g^{-1}}$. At $c_{200}=16$ the exclusion extends to small fractions because the NFW halo itself already predicts a density at $150$~pc below the measured value. At $c_{200}=28$ the excluded region is also bounded from above. This rise is the core contraction phase of the isothermal Jeans solution, in which the matching conditions admit a low density and a high density solution and the central density grows along the low density branch past the largest core \cite{Jiang2023,Yang2024}; we return to it below.

The upper boundary of the excluded region at $c_{200}=28$ is a consequence of evaluating every halo at the same age. In Section~\ref{sec:results}, the age was capped at $13.7$~Gyr, so the gravothermal stage $t_{\rm age}/t_0$ increased with cross section up to $100\,t_0$; for Draco the age is fixed at $10$~Gyr, so the stage $t_{\rm age}/t_0$ increases with cross section. Figure~\ref{fig:draco_stage_map} shows $t_{\rm age}/t_0$ across the $(c_{200},\sigma/m)$ plane for $f_{\rm SIDM}=1$ and Draco's median mass. The core is largest at $t_{\rm age}/t_0\approx100$ \cite{Palubski2024}. At later stages the core slowly contracts and the central density rises, by about a factor of two between $t_{\rm age}/t_0\approx100$ and $\approx230$. Throughout this range an isothermal core in equilibrium with the NFW envelope exists and the Jeans model continues to describe the density profile accurately \cite{Jiang2023,Yang2024,Li2026}. The contraction is a surprising property of the sequence of matched equilibrium solutions itself. Without any heat transport entering the model, each state is a stable hydrostatic equilibrium, and the central density of the solution selected by the matching conditions increases with $\sigma/m \times t_{\rm age}$ beyond $t_{\rm age}/t_0\approx100$. In a real halo, this contraction is a slow evolution through this sequence of equilibrium states, driven by the outward flow of heat across $r_{\rm match}$, rather than an instability of the equilibrium. Beyond $t_{\rm age}/t_0\approx 400$, no isothermal core matched to the NFW envelope satisfies the three matching conditions for the required value of $(\sigma/m)\,t_{\rm age}$; this point marks the onset of gravothermal collapse \cite{Elbert2018,Jiang2023,Yang2024}.

The exclusion depends on the model only through the density at $150$~pc, which is the quantity predicted most reliably from the matching stability criteria. In a simulated halo the region with a flat velocity dispersion shrinks toward the center during the contraction phase because $r_{\rm match}$ is set by $\tau(r_{\rm match})=1$. The model therefore spreads the kinetic energy of the core over too large a volume and predicts a central velocity dispersion that is too low, while the density profile (which depends on the enclosed mass) is still reproduced. The gravothermal fluid model, calibrated on isolated $N$-body halos, reaches the density minimum earlier and at a density about twice that of the Jeans model~\cite{Yang2024}, whereas cosmological halos, whose accretion and mergers delay the evolution, follow the Jeans model more closely~\cite{Jiang2023}. Tidal stripping by the Milky Way acts in the opposite direction and shortens the collapse time~\cite{Slone2023,Nishikawa2020}. The gravothermal evolution stage that halos reach in Figure~\ref{fig:draco_stage_map} thus carry an uncertainty of up to a factor of two toward smaller cross sections, which for the fiducial halo could weaken the exclusion near the top of the window at $f_{\rm SIDM}\approx1$; the critical fraction, set near $\sigma/m\approx1~{\rm cm^2\,g^{-1}}$ is unaffected.

\end{document}